\documentclass{optica-article}

\journal{opticajournal} 

\articletype{Research Article}

\usepackage{lineno}
\usepackage{xcolor}

\begin{document}

\title{Controlled Atmospheric Turbulence Emulation for Free-Space Optical Links: CW and Ultrashort-Pulse Laser Comparison}

\author{A. Garc\'ia-Zambrana,\authormark{1,*}
J. M. Garrido-Balsells,\authormark{1}
A. Puerta-Notario,\authormark{1}
B. Castillo-Vázquez,\authormark{1}
F. L\'opez-Gonz\'alez,\authormark{1}
J. Rosses,\authormark{2,3}
and P. Pérez-Millán \authormark{2}}

\address{\authormark{1}Wireless Optical Communications Laboratory,
Telecommunication Research Institute (TELMA),
Universidad de M\'alaga, M\'alaga, Spain}
\address{\authormark{2}R+D Department, FYLA LASER S.L., Guillermo Marconi 14, Paterna, 46980, Valencia, Spain}
\address{\authormark{3}Universitat Jaume I, Avinguda de Vicent Sos Baynat, Castellón de la Plana, 12006, Castelló, Spain}

\email{\authormark{*}agz@uma.es}

\begin{abstract}
Free-space optical (FSO) links are strongly affected by atmospheric turbulence,
which induces irradiance fluctuations, temporal fading, and link outages.
Laboratory turbulence emulation provides a statistically stable framework
for experimentally characterizing these effects and for evaluating
alternative optical sources under equivalent channel conditions. In this work, we present a controlled atmospheric turbulence emulation chamber for free-space optical link studies and characterize its behavior using normalized irradiance variance, probability density function fitting, temporal coherence time, outage probability, level-crossing rate, and average fade duration. The experimentally generated turbulence regimes are further reproduced with an equivalent phase-screen-based wave-optics model, providing an accurate agreement in marginal irradiance statistics and temporal fading observables.

As a representative use case of the emulation platform, continuous-wave (CW) and
ultrashort-pulse laser (USPL) transmission at 1550~nm are compared under equal average optical power and nominally equivalent chamber turbulence conditions. The CW/USPL difference in scintillation strength is found to be regime dependent:
the USPL variance is slightly lower in the weak regime but clearly larger under moderate and strong turbulence. In contrast, USPL consistently exhibits a longer coherence time, lower
level-crossing rate, and longer fade duration. The irradiance-domain outage
probability remains comparable in the weak regime and becomes higher
for USPL under moderate and strong turbulence. However, when the temporal
concentration of optical power is represented through an effective peak-to-average optical power ratio (PAOPR) related gain in a simplified receiver-level signal-to-noise ratio (SNR) model, USPL is predicted to reduce the modeled system-level outage probability. These results highlight the need to distinguish between physical channel statistics and system-level performance when assessing pulsed optical transmission through turbulent FSO channels.
\end{abstract}

\section{Introduction}

Free-space optical (FSO) communication is a promising technology for high-capacity wireless transmission because it offers large optical bandwidth, narrow beam divergence, license-free operation, and high spatial confinement. These advantages make FSO attractive for terrestrial backhaul, satellite-to-ground, inter-satellite, and secure short-range optical wireless links. However, the performance and availability of FSO links remain strongly limited by the propagation medium.

Atmospheric turbulence is one of the main impairments in FSO systems. Random temperature and pressure inhomogeneities produce refractive-index fluctuations along the optical path, leading to wavefront distortion, beam wander, scintillation, and temporal fading of the received irradiance~\cite{Andrews2005}. These effects may reduce the received signal-to-noise ratio, increase the bit error rate, and produce outage events when the received optical power falls below the detection threshold.

Outdoor measurements provide realistic channel conditions, but they are usually difficult to reproduce and control. Environmental parameters such as wind, thermal gradients, humidity, aerosols, and background illumination can vary during a measurement campaign, making it difficult to isolate specific turbulence effects or to compare different optical sources under strictly identical instantaneous channel conditions. Controlled laboratory turbulence emulation chambers are therefore valuable tools for systematic FSO research, provided they allow for the generation and quantitative characterization of controlled and statistically stable turbulence regimes.

In this paper, we present the experimental characterization of an atmospheric turbulence emulation chamber, along with the necessary peripheral hardware and software tools, designed specifically for research on FSO communication systems. The chamber generates refractive-index fluctuations by controlled mixing of hot and cold air flows along an extended optical path. The received irradiance is analyzed using statistical and temporal metrics, including normalized variance, empirical probability density functions, coherence time, outage probability, level-crossing rate, and fade duration. This allows the emulated channel to be evaluated not only in terms of scintillation strength, but also in terms of communication-relevant fading dynamics.

As a representative use case, the chamber is used here to compare continuous-wave (CW) and ultrashort-pulse laser (USPL) transmission at 1550~nm under nominally equivalent chamber settings and equal average optical power. The purpose of this comparison is not to claim that the physical atmospheric channel is modified by the optical source, but to assess whether the effective statistics observed at the receiver differ when the link is excited and detected using a pulsed optical waveform. In particular, the analysis focuses on whether USPL transmission modifies the temporal fading behavior, outage probability, and occurrence of deep fades compared with CW transmission.
Ultrashort-pulse laser sources have recently attracted attention for free-space optical transmission because their high peak-to-average optical power ratio may provide robustness advantages in lossy or turbulence-impaired media~\cite{Miller2003USPLBenefits,Garrido-Balsells:12}. Previous works have investigated the propagation of high-peak-power laser beams through optical turbulence and the temporal broadening of short optical pulses due to atmospheric dispersion, turbulence, and aerosol-induced radiative effects~\cite{Helle2019HighPeakPower,Bouhadda2020PulseBroadening,Lu2012PulseBroadening,Sunilkumar2021PulseBroadeningAerosols}.
Indoor chamber experiments have also been used to evaluate mode-locked laser carriers in degraded FSO channels. For example, Lin et al.\ investigated 1.55 and 2.04~$\mu$m actively mode-locked fiber lasers in a simulated smoke channel, showing wavelength-dependent attenuation, power fluctuations, and bit error rate (BER) performance under controlled visibility conditions~\cite{Lin2020SmokeModeLocked}.
In addition, recent patent literature has proposed USPL-based optical communication architectures for operation through lossy media~\cite{ChaffeeUSPL2023,Attochron2025}, although the underlying channel-level and system-level mechanisms remain insufficiently validated experimentally. This motivates the use of controlled emulation platforms to separate physical propagation effects from detection-level performance metrics.

The main contributions of this work are:
\begin{itemize}
    \item Development and experimental characterization of a compact thermal-turbulence FSO emulator combining forced hot/cold-air mixing, active airflow extraction, and a folded multi-segment optical path to increase the effective interaction length within a scaled laboratory footprint.
    \item Validation of the generated turbulence regimes through irradiance variance, probability density and cumulative functions (PDF/CDF) analysis, coherence time, level crossing ratio (LCR), average fading duration (AFD), and outage probability (OP).
    \item Wave-optics calibration and physical-consistency assessment of the emulated turbulence regimes through an equivalent phase-screen and frozen-flow model, with agreement across marginal, temporal, and distribution-level statistics.
    \item Demonstration of the emulation platform through a representative CW/USPL comparison at 1550~nm under equal average optical power and nominally equivalent chamber settings.
    \item Demonstration that USPL transmission leads to slower but more persistent fading dynamics, with larger coherence time, lower LCR, and higher AFD.
    \item Distinction between measured irradiance-domain outage and model-based system-level signal-to-noise (SNR) outage, showing how an effective receiver gain related to the peak-to-average optical power ratio (PAOPR) can predict lower system-level outage even when the measured irradiance statistics are less favorable.
\end{itemize}

The remainder of the paper is organized as follows. Section~\ref{sec:chamber} describes the turbulence emulation chamber. Section~\ref{sec:setup} presents the optical setup and measurement protocol. Section~\ref{sec:methods} introduces the statistical and temporal characterization methods. Section~\ref{sec:results_chamber} validates the generated turbulence regimes experimentally. Section~\ref{sec:waveoptics_validation} provides a wave-optics validation of the chamber. Section~\ref{sec:cw_uspl} presents a representative CW/USPL use case. Section~\ref{sec:discussion} discusses the physical interpretation and limitations. Finally, Section~\ref{sec:conclusion} summarizes the main conclusions.

\section{Atmospheric Turbulence Emulation Chamber}
\label{sec:chamber}
The experimental platform is based on a controlled atmospheric turbulence emulation chamber designed to reproduce refractive-index fluctuations under controlled and statistically stable laboratory conditions. The chamber generates turbulence by mixing hot and cold air flows along an extended optical path, producing spatial and temporal variations of the refractive index that affect the propagation of the optical beam.

The turbulence generation mechanism relies on the interaction of two air streams at different temperatures, injected into the chamber with controlled flow rates. The temperature difference between the hot and cold flows induces refractive-index gradients, which evolve dynamically as the air streams mix along the propagation path. This approach allows the turbulence strength to be adjusted by modifying the temperature difference and airflow conditions, consistently with established refractive-index temperature dependence and hot-air optical-turbulence generation approaches~\cite{owens1967optical,Keskin:06}.

Recent laboratory turbulence chambers have shown that strong optical fluctuations can be produced through controlled thermal gradients and forced airflow, with configurations ranging from meter-scale FSO chambers to compact high-gradient cells~\cite{Rajbhandari2015Controlled,Dhruv2026Chamber}. Similar hot-air optical-turbulence chambers have been used to characterize beam-wander effects under controlled temperature-gradient conditions, showing that beam-centroid variance increases with turbulence strength~\cite{Kaushal2011BeamWander}. The new design presented in this article does not rely on a new turbulence-generation principle; instead, it combines forced hot/cold-air mixing with active extraction and a folded multi-segment optical path so that the optically relevant turbulent interaction region is extended within a scaled footprint.

The proposed chamber therefore incorporates an extended propagation path achieved through multiple optical segments, together with angled air injection and extraction points. This configuration substantially increases the effective interaction length between the optical beam and the turbulent medium and enables substantial irradiance fluctuations to be generated over a sub-meter effective path.

The turbulence strength is indirectly controlled through the temperature difference between the injected air flows and the operating conditions of the ventilation system through the dependence of the structure parameter of the refraction index, $C_n^2$, and the structure parameter of the temperature, $C_T^2$, expressed as
\begin{equation}
    C_n^2=\left(79\cdot 10^{-6} \frac{P}{T(T+\Delta T)}\right)^2 \cdot C_T^2, 
\label{eq:Cn2-DT}
\end{equation} 
\noindent where $P$ is the atmospheric pressure in millibars, considered constant for horizontal FSO links, $T$ and $T_h=T+\Delta T$ are respectively the cold and hot air flows temperatures in kelvin, and $C_T^2$ is the temperature structure parameter, defined as $C_T^2=\mathbb{E}[\Delta T^2]\cdot R_{\Delta T}^{-2/3}$ for a random temperature variation $\Delta T$ between two points separated from each other a distance $R_{\Delta T}$. The expression employed here for the $C_n^2$ parameter is then
\begin{equation}
    C_n^2=\left(79\cdot 10^{-6} \frac{P}{T(T+\Delta T)}\right)^2 \cdot \mathbb{E}[\Delta T^2]\cdot R_{\Delta T}^{-2/3}.
\label{eq:Cn2-DT}
\end{equation} 
\noindent where $\mathbb{E}[\cdot]$ represents the statistical average.

Although a direct measurement of the refractive-index structure parameter is not performed in this work, the generated turbulence regimes are characterized experimentally through statistical metrics extracted from the received optical signal. Concretely, the practical quantification of the random fluctuation of the received optical intensity is performed using the normalized statistical variance of the received optical signal, called the scintillation index, defined as
\begin{equation}
\sigma_{I}^2=\frac{\mathbb{E}[I^2]}{\mathbb{E}[I]^2}-1,
\label{eq:Scintillation_index}
\end{equation}
\noindent where $I$ is the received optical intensity. As a reference for measuring the intensity of turbulence in an optical link, the Rytov variance is used, defined as
\begin{equation}
\sigma_R^2=1.23C_n^2 k^{7/6}L^{11/6},
\label{eq:Rytov}
\end{equation}
where $k=2\pi/\lambda$ is the wavenumber and $L$ is the link length. Depending on the values taken by $\sigma_R^2$, the following turbulence intensity ranges are established in the literature: weak for $\sigma_R^2<1$, moderate for $\sigma_R^2\approx1$ and strong for $\sigma_R^2>1$ \cite{Andrews2005}. Under weak turbulence, $\sigma_I^2\approx \sigma_R^2$, what will be used as reference to calibrate the behavior of the turbulence emulation chamber.

The basis that allows emulating atmospheric behavior in a small generator is the scalability of the problem using the equation \eqref{eq:Rytov}, so that the objective is established to obtain a specific variance of the received optical signal, since it is reflection of the atmospheric scintillation effect. All this assuming that the operating conditions of the chamber allow us to assume that Kolmogorov's theory is valid and the homogeneity and isotropy of the turbulent phenomenon inside the chamber is maintained. Thus, taking into account the proportionality of the Rytov variance with respect to $C_n^2$, $\lambda$ and $L$, the reduction of the variable $L$ to the dimensions of the link that is generated in the laboratory is compensated with an increase of the parameter $C_n^2$ through the corresponding temperature gradient $\Delta T$, according to the equation \eqref{eq:Cn2-DT}.

The chamber is designed to provide stable operating conditions over the duration of each individual measurement. For a given set of parameters, the turbulence regime remains statistically stationary over the acquisition interval, allowing consistent extraction of temporal and statistical descriptors of the optical channel. 

\begin{figure}[htbp]
    \centering
    \includegraphics[width=0.8\linewidth]{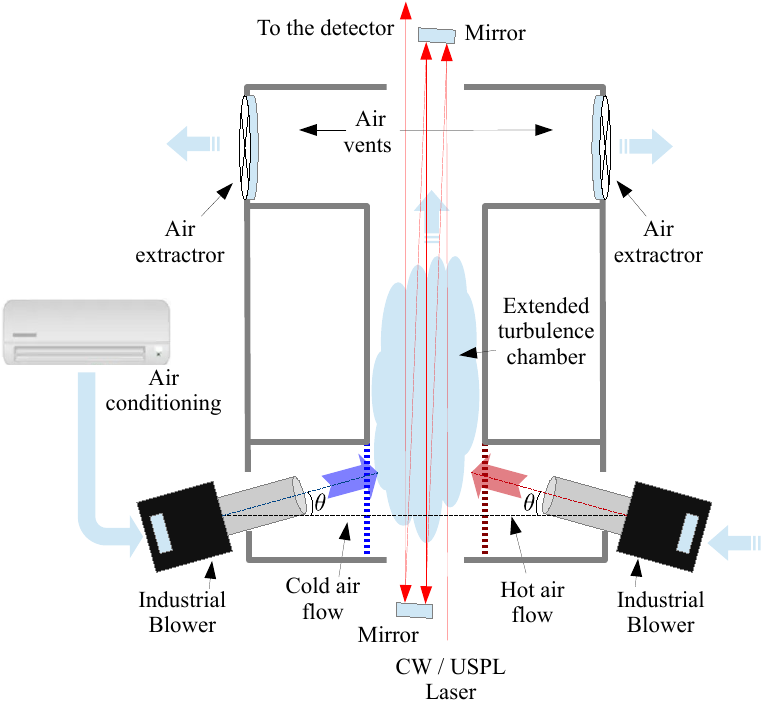}
    \caption{Schematic representation of the atmospheric turbulence emulation chamber. Hot and cold air flows are injected into the chamber, at a deviation angle $\theta$, to generate controlled refractive-index fluctuations along an extended multi-segment optical path. Air extractors are used to enlarge and stabilize the turbulent region affecting the propagated optical beam.}
    \label{fig:chamber_scheme}
\end{figure}
The scheme of the proposed turbulence chamber, which has been built, is shown in Fig.~\ref{fig:chamber_scheme}. The setup dimensions are 60 cm wide, 80 cm long and 20 cm high, with a turbulence chamber cross section of 20x20 cm. As shown, two industrial blowers are employed to generate the cold and hot air flows, each one with the capacity to generate air flows from 100 to 400 l/min up to a temperature of 650 $^{\circ}$C. The cold air temperature is fixed and stabilized with a controlled air conditioner whose output is driven to the inlet of the cold-air blower. Unlike the turbulence generators described in the literature, the blowers are not facing each other, but are configured by directing their outlets at a deviation angle $\theta$ toward the central channel of the generator, so that the speed of the air flows favors the extension of the interaction zone and thus increase the effective size of the turbulence chamber. At the same time, the possible thermal interaction between the blowers is reduced as the hot flow does not affect directly the cold air blower, which also uses the air generated by a temperature-stabilized air conditioner as inlet flow. The deviation angle $\theta$ has been optimized, through empirical adjustment, to maximize the increase in the air flows interaction. Finally, air extractors are incorporated in both outlets, to promote, on the one hand, a greater extension of the turbulent zone by forcing greater movement of the air flows generated by the blowers towards the outlets and, on the other hand, to avoid heating of the internal structure of the generator, especially at higher temperatures.

\begin{figure}[t]
    \centering
    \includegraphics[width=0.5\linewidth]{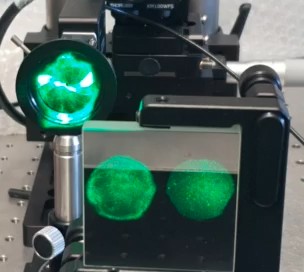}
    \caption{Calibration beam footprint evolution along the multi-segment optical path of the turbulence emulation chamber. The images correspond, from right to left, to different propagation lengths (1×, 3×, and 5× segments). As the effective path length increases, the beam exhibits stronger speckle patterns and beam wander, illustrating the cumulative effect of turbulence along the folded optical path.}
    \label{fig:footprint_multipath}
\end{figure}

The optical path is folded with a multi-segment configuration using mirrors in order to increase the effective interaction length between the beam and the turbulent medium and, thus, the effective propagation length within a compact geometry. In the implementation here presented, the folding factor is 5, i.e. the optical signal passes by the turbulence chamber 5 times before arrive at the receiver. This effect is illustrated in Fig.~\ref{fig:footprint_multipath}, where the beam footprint of a calibration visible laser at $\lambda\approx 520$ nm is observed at different positions along the propagation path from right to left, showing the cumulative effect of the turbulence-induced fluctuations.

\section{Experimental Setup and Measurement Protocol}
\label{sec:setup}

The optical transmission system consists of two fiber-pigtailed laser sources operating at a wavelength of 1550~nm: a continuous-wave (CW) laser and an ultrashort-pulse laser (USPL). The CW source is a laser diode from Thorlabs, since the USPL source is an ARCHE femtosecond fiber laser from Fyla, emitting optical pulses at a nominal repetition rate of 65~MHz~\cite{FYLAArcheDatasheet}. Both sources are adjusted to operate under equivalent average optical power conditions to perform a fair comparison between the experiments.

\begin{figure}[b]
    \centering
    \includegraphics[width=\linewidth]{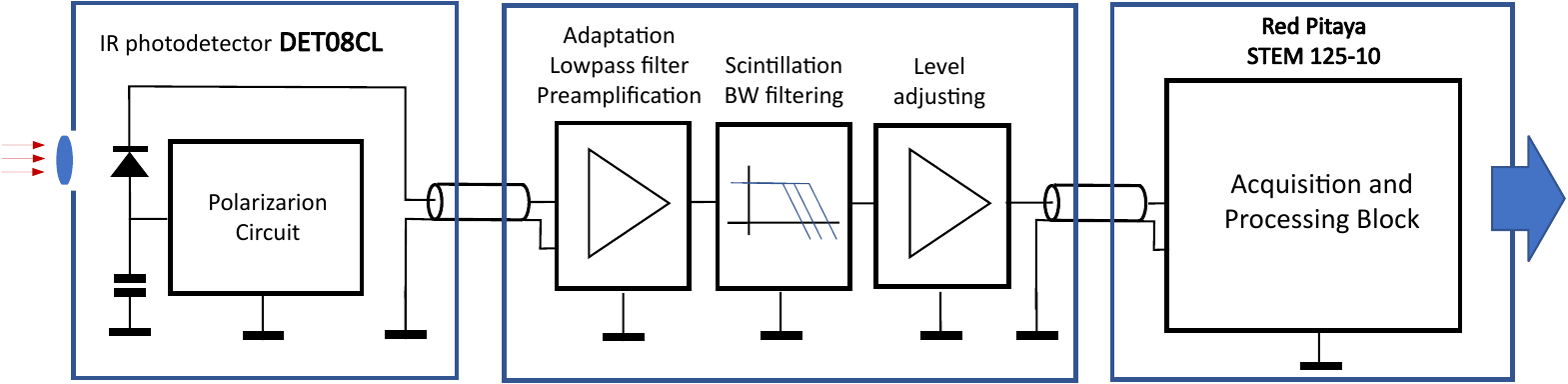}
    \caption{Block diagram of the optical signal acquisition and processing subsystem.}
    \label{fig:Diagram_RX}
\end{figure}

The optical beam is collimated and directed through the turbulence emulation chamber, where it propagates, as described, through a 5× folded link configuration along the controlled turbulent medium. At the receiver side, the optical signal is detected using a Thorlabs DET08CL(/M) InGaAs PIN photodetector, with an $80~\mu$m active-area diameter, a nominal $5$~GHz $(-3~\mathrm{dB})$ bandwidth, and an integrated free-space ball lens with a $0.8$~mm clear aperture. The detector output is subsequently low-pass filtered to $10$~kHz and acquired at a sampling rate of $25$~kHz. Consequently, the analyzed electrical time series represent the slowly varying received-power fluctuations associated with the turbulent channel, avoiding any dependence on the time-varying transmitted signal format. A block diagram of the acquisition and processing subsystems is shown in Fig. \ref{fig:Diagram_RX}.
Each experimental condition was evaluated using long-duration time series to ensure convergence of the estimated statistical metrics.

The acquired time series was divided into stationary intervals to guarantee the validity of the statistical analysis. Each segment was normalized with respect to its mean value in order to remove slow variations in received power and focus on turbulence-induced fluctuations. 

To quantify the robustness of the CW/USPL comparison against this intra-record variability, confidence intervals were also estimated from the segment-level metrics. For each representative regime, $10^4$ bootstrap realizations were generated for the mean scintillation variance and coherence time, as well as for the differences $\Delta\sigma_I^2=\overline{\sigma_{I,\mathrm{USPL}}^2}-\overline{\sigma_{I,\mathrm{CW}}^2}$ and $\Delta\tau_c=\overline{\tau_{c,\mathrm{USPL}}}-\overline{\tau_{c,\mathrm{CW}}}$, where the overbar denotes averaging over the stationary segments. A moving-block bootstrap using five consecutive 1~s segments per block was used as a conservative sensitivity check for residual dependence between adjacent segments. The resulting intervals therefore quantify intra-record statistical robustness and should not be interpreted as repeatability across independent experimental runs.

The experiments are conducted for different turbulence conditions by varying the temperature of the hot air flow while maintaining the cold air flow at a constant reference value. For each operating condition, CW and USPL measurements were performed sequentially under the same chamber settings and acquisition protocol to ensure a fair comparison and statistical consistency of the extracted metrics.

The main experimental parameters required to reproduce the CW/USPL comparison are summarized in Table~\ref{tab:experimental_parameters}.

\begin{table}[thbp]
    \centering
    \caption{Experimental parameters for the turbulence emulation and CW/USPL comparison.}
    \label{tab:experimental_parameters}
    \begin{tabularx}{\textwidth}{lX}
        \hline
        \textbf{Parameter} & \textbf{Value / description} \\
        \hline
        Infrared operating wavelength & 1550~nm \\
        Visible calibration wavelength & approximately 520~nm \\
        CW source average optical power & Matched to USPL average \\
        USPL central wavelength & 1550~$\pm$5~nm \\
        USPL source average optical power & Nominal $\sim$25~mW \\
        USPL repetition rate & 65~$\pm$2~MHz \\
        USPL pulse duration & $\leq$250~fs \\
        Beam diameter at chamber input & 20 mm \\
        Effective folded propagation length & Folded optical path, $L_{eff} = 0.75$ m \\
        Hot-air temperature settings & 50--200~$^\circ$C \\
        Cold-air reference temperature & 18~$^\circ$C \\
        Extractor / airflow configuration & Extractors ON; hot/cold mixing \\
        Photodetector & Thorlabs DET08CL(/M), InGaAs PIN \\
        Active-area diameter / detector bandwidth & $80~\mu$m / 5~GHz ($-3$~dB) \\
        Free-space lens clear aperture & 0.8~mm \\
        Post-detection low-pass filter bandwidth & 10~kHz \\
        Acquisition sampling rate & 25~kHz \\
        Acquisition duration per condition & 2~min (120~s) \\
        Stationary segment duration / number of segments & 1~s / 120 segments \\
        Normalization procedure & Segment-wise mean normalization \\
        \hline
    \end{tabularx}
\end{table}

\subsection{Visible-laser calibration and wavelength scaling}

Prior to the CW/USPL comparison at 1550~nm, an initial calibration of the turbulence emulation chamber was performed using a visible CW laser source with a wavelength of around 520~nm. This visible-wavelength calibration facilitated beam alignment along the folded multi-segment optical path and provided an independent verification of the turbulence-generation mechanism.

According to equations \eqref{eq:Cn2-DT} and \eqref{eq:Rytov}, the scintillation index under weak-fluctuation conditions, can be approximated for the chamber geometry considered in this work as
\begin{equation}
\sigma_I^2\approx\sigma_R^2 \simeq 1.23
\left(
79\times10^{-6}
\frac{P}{T(T+\Delta T)}
\right)^2
\Delta T^2
R_{\Delta T}^{-2/3}
\left(
\frac{2\pi}{\lambda}
\right)^{7/6}
L_{\mathrm{eff}}^{11/6},
\label{eq:rytov_chamber}
\end{equation}
where $L_{\mathrm{eff}}$ is the effective length of the optical path affected by turbulence.

This expression provides a physical link between the chamber control parameters and the measured scintillation variance. In particular, it explicitly shows the wavelength dependence of the scintillation strength through the factor $(2\pi/\lambda)^{7/6}$, while the turbulence-generation mechanism itself is governed by the temperature gradient and airflow geometry.

The visible-laser calibration was performed with both chamber air extractors switched off and on. Activating the extractors modifies the internal airflow distribution and increases the effective turbulent region along the optical path.

\begin{figure}[t]
    \centering
    \includegraphics[width=0.85\textwidth]{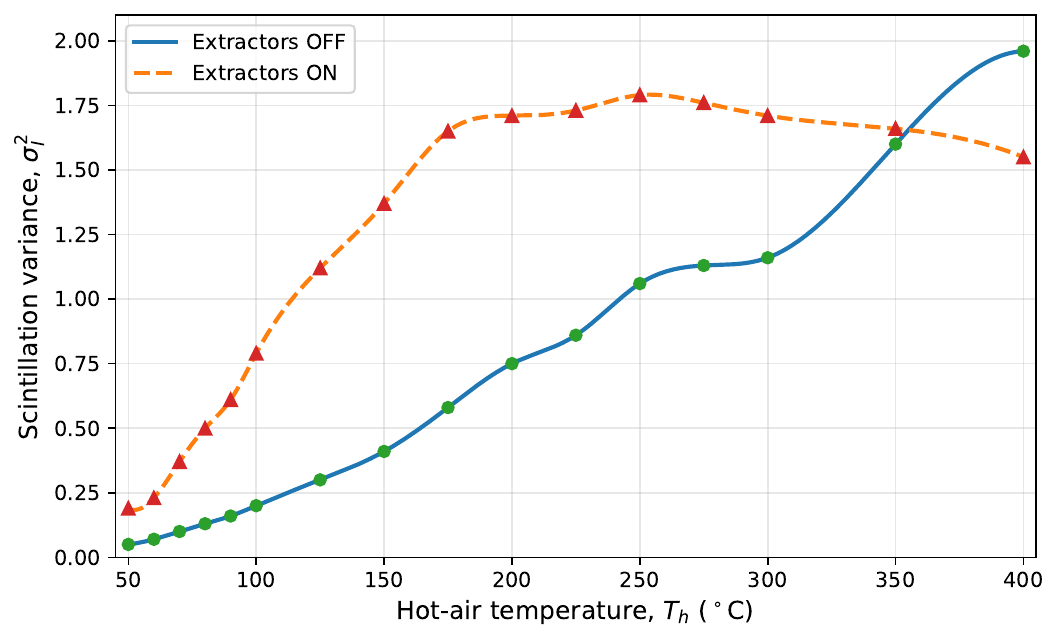}
    \caption{Visible-laser calibration of the turbulence emulation chamber. The scintillation variance is shown as a function of hot-air temperature for two airflow configurations: extractors OFF and extractors ON\@. Activating the extractors enhances air mixing and increases the effective turbulent region, leading to stronger scintillation for a given temperature.}
    \label{fig:visible_calibration}
\end{figure}

As shown in Fig.~\ref{fig:visible_calibration}, the activation of the extractors produces a significant increase in scintillation variance, particularly at moderate temperature gradients, allowing turbulence intensities to be generated from the inertial range to the saturation regime. This behavior confirms that the turbulence strength can be effectively controlled not only through temperature differences but also through airflow dynamics.

\begin{figure}
    \centering
    \includegraphics[width=0.85\linewidth]{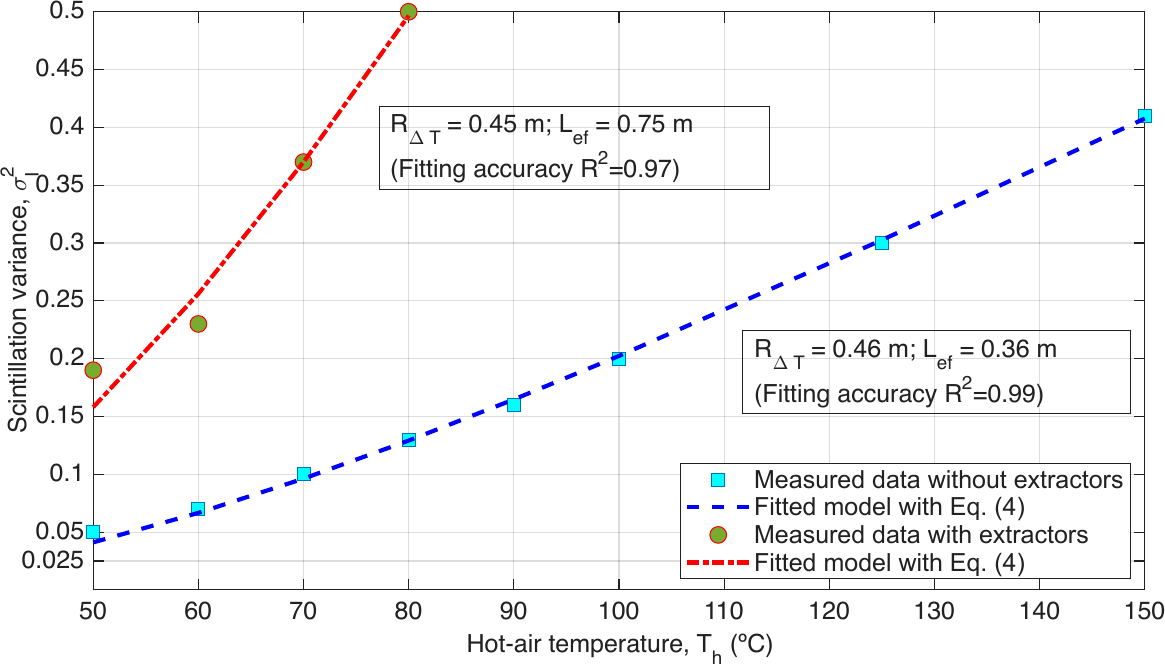}
    \caption{Least squares fitting of the measured variances without air extraction (blue) and with extraction (red) for the temperature range that allows approximating the variance of Rytov for the measured scintillation index.}
    \label{fig:vis_cal_fitting}
\end{figure}

Least-squares fitting of the measured variance to Eq.~\eqref{eq:rytov_chamber}, and restricted to the weak-fluctuation regime where the Rytov approximation is applicable, provided consistent estimates of the effective flow separation and turbulent path length, confirming that the extractors significantly increase $L_{\mathrm{eff}}$ and therefore enhance the generated scintillation for a given temperature difference. In Fig. \ref{fig:vis_cal_fitting} the least squares fitting of the measured data and equation \eqref{eq:rytov_chamber} are shown for both experiments without and with extractors running. The accuracy of the fitting is corroborated through the coefficient of determination $R^2$, defined in Eq.~\eqref{eq:R2}.

The same formulation also provides a first-order prediction of the change in scintillation variance when moving from the visible calibration wavelength to the 1550~nm infrared wavelength used in the CW/USPL experiments. Since $\sigma_R^2\propto \lambda^{-7/6}$, the expected scaling factor between 520~nm and 1550~nm is
\begin{equation}
\frac{\sigma_R^2(520~\mathrm{nm})}{\sigma_R^2(1550~\mathrm{nm})}
=
\left(\frac{1550}{520}\right)^{7/6}
\simeq 3.58.
\label{eq:wavelength_scaling}
\end{equation}

The experimentally observed variance values at 1550~nm were consistent with this scaling, thereby supporting the validity of the chamber calibration and confirming that the subsequent infrared measurements are physically coherent with the expected wavelength dependence of scintillation.

\begin{figure}
    \centering
    \includegraphics[width=0.85\linewidth]{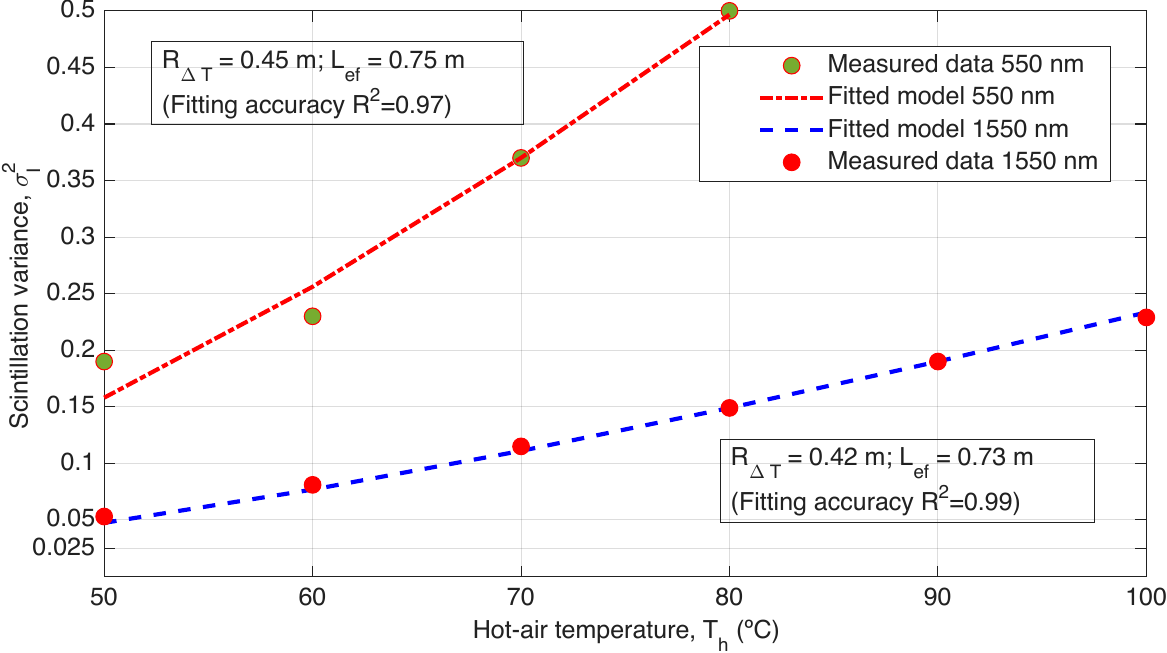}
    \caption{Least squares fitting of the measured variances for $\lambda=1550$ nm (blue) and  $\lambda=550$ nm (red) for the temperature range that allows approximating the variance of Rytov for the measured scintillation index.}
    \label{fig:vis-ir_cal_fitting}
\end{figure}

In Fig. \ref{fig:vis-ir_cal_fitting}, where the equivalent efficient parameters $R_{\Delta T}$ and $L_{eff}$ are obtained for both visible and IR sources, which results in the validity of the fitting performed and in the coherence of the calculated efficient distances, providing the capacity to estimate the effect of turbulence generated with the scaled emulator under different channel conditions.

For context, Dhruv \textit{et al.} recently reported a custom thermal/forced-flow chamber in which the maximum measured scintillation index at 520~nm reached approximately 2.39 and discussed wavelength scaling toward 1550~nm~\cite{Dhruv2026Chamber}. Applying their reported $\lambda^{-7/6}$ scaling gives a 1550-nm fluctuation level of the same order as the strongest regime measured here. This comparison is intended only as an order-of-magnitude benchmark, since the two experiments use different chamber geometries, receiver configurations, and turbulence-estimation procedures.

\section{Statistical and Temporal Characterization Methods}
\label{sec:methods}
This section introduces the characterization metrics considered in this work, classified in two groups: irradiance-related and time-related parameters. They have been selected to provide a deep analysis of the measured data for both sources and different turbulence conditions generated in the emulation chamber.

\subsection{Normalized irradiance and scintillation variance}

Let $I(t)$ denote the received time-dependent optical irradiance. The normalized irradiance is defined as
\begin{equation}
    I_n(t)=\frac{I(t)}{\langle I(t)\rangle},
\end{equation}
where $\langle\cdot\rangle$ denotes temporal averaging over a stationary measurement interval. In contrast, for segment-level metrics, an overbar denotes averaging across all stationary segments. Under the stationarity assumption adopted for each measurement segment, these temporal averages are used as experimental estimators of the statistical moments $\mathbb{E}[\cdot]$ appearing in Eq.~\eqref{eq:Scintillation_index}. The scintillation variance, or scintillation index, is then computed as
\begin{equation}
    \sigma_I^2 = \langle I_n^2(t)\rangle - \langle I_n(t)\rangle^2.
\end{equation}
Since $I_n(t)$ is normalized to unit mean, this reduces to
\begin{equation}
    \sigma_I^2 = \langle I_n^2(t)\rangle - 1.
\end{equation}

\subsection{PDF and CDF estimation}
The empirical PDF of $I_n$ is estimated from normalized histograms, whereas the empirical CDF is defined as
\begin{equation}
    \hat{F}_{I}(x)=\frac{1}{N}\sum_{k=1}^{N}
    \mathbf{1}_{\{I_n[k]\leq x\}},
\end{equation}
where $N$ is the number of samples and $\mathbf{1}_{\{\cdot\}}$ denotes the indicator function, which equals one when the condition inside braces is satisfied and zero otherwise.

The measured distributions are compared with standard turbulence fading models~\cite{Andrews2005}. For weak turbulence, the lognormal PDF of the received optical irradiance is given by
\begin{equation}
    f_I(i)=\frac{1}{i\sigma_{\ell}\sqrt{2\pi}}
    \exp\left[-\frac{(\ln i-\mu_{\ell})^2}{2\sigma_{\ell}^2}\right],
    \qquad i>0,
\end{equation}
\noindent with $\mu_l$ and $\sigma_l$ being the mean and standard deviation of $\ln i$, respectively.

For moderate-to-strong turbulence, the gamma-gamma PDF is expressed as
\begin{equation}
    f_I(i)=
    \frac{2(\alpha\beta)^{(\alpha+\beta)/2}}
    {\Gamma(\alpha)\Gamma(\beta)}
    i^{(\alpha+\beta)/2-1}
    K_{\alpha-\beta}\left(2\sqrt{\alpha\beta i}\right),
    \qquad i>0,
\end{equation}
where $\alpha$ and $\beta$ are the large-scale and small-scale fluctuation parameters, respectively, and $K_{\nu}(\cdot)$ is the modified Bessel function of the second kind.

The goodness of fit is evaluated through the coefficient of determination
\begin{equation}\label{eq:R2}
    R^2 = 1-
    \frac{\sum_m\left(h_m-\hat{h}_m\right)^2}
    {\sum_m\left(h_m-\bar{h}\right)^2},
\end{equation}
where $h_m$ and $\hat{h}_m$ denote the empirical and fitted PDF values at the histogram bin centers, respectively, and $\bar{h}$ denotes the mean of the empirical PDF values over the $M$ histogram bins.

\subsection{Irradiance-domain outage probability}

The irradiance-domain outage probability is defined as
\begin{equation}
    P_{\mathrm{out},I}(I_{\mathrm{th}})=
    \Pr\left(I_n<I_{\mathrm{th}}\right)
    =F_I(I_{\mathrm{th}}),
\end{equation}
where $I_{\mathrm{th}}$ is the normalized irradiance threshold. In this work, a representative threshold of $I_{\mathrm{th}}=0.5$ is used as a reference, corresponding to $-3$~dB with respect to the mean optical irradiance.

\subsection{System-level outage including PAOPR}

The previous outage definition is based directly on the measured normalized irradiance. To explore how the temporal concentration of optical power could affect receiver-level performance under equal average optical power, we introduce an effective gain factor $\xi$, with $\xi=1$ for the CW reference and $\xi>1$ for the USPL case. 

The PAOPR parameter is defined as the ratio between the optical peak power and the average power of the transmitted signal, with the goal of characterizing the time-dependent concentration of the optical power within each of the transmitted optical symbol. In this sense, while the CW source emits approximately constant optical power, leading to a transmitted $\text{PAOPR}_{CW}=1$, the USPL source concentrates the same average optical power into short-duration pulses, resulting in a much larger optical peak power~\cite{BinhNgo2011} and thus, in a  transmitted $\text{PAOPR}_{USPL}>1$. For instance, for a pulsed waveform with pulse duration $T_p$ and repetition period $T_r$, the duty cycle is $D=T_p/T_r$. Under equal average optical power, the transmitted $\text{PAOPR}_{USPL}$ scales approximately as
\begin{equation}
    \mathrm{PAOPR}_{USPL}\approx \frac{1}{D}.
\end{equation}

For the USPL source used here, with a repetition rate of 65~MHz and sub-picosecond pulse duration, this transmitted optical ratio can reach values of order $10^4$--$10^5$. However, the effective electrical benefit produced by this temporal concentration depends on the complete detection chain and need not equal the ideal transmitted optical PAOPR. This is the physical motivation for the introduction of the parameter $\xi$, which is an effective receiver-level gain factor related to the peak-to-average characteristics of the optical signals, but that may be substantially smaller than the transmitted PAOPR because of pulse shape, detector impulse response, receiver bandwidth, noise statistics, and post-detection temporal averaging. With the previously described measurement chain, the recorded signal does not resolve the individual ultrashort optical pulses or the $65$~MHz pulse train; it represents the low-frequency envelope relevant to the turbulence-induced received-power fluctuations. Consequently, although $\xi$ depends on the PAOPR at the optical source, it should be interpreted as a receiver-level model parameter affected by the receiving, acquisition and processing elements.

Within the simplified direct-detection mapping considered in this paper, an effective electrical SNR variable is modeled as
\begin{equation}
    \gamma(t)=\gamma_0\,\xi\,I_n^2(t),
    \label{eq:snr_model}
\end{equation}
where $\gamma_0$ denotes a reference CW electrical-SNR level within the model. It is not inferred here from a direct instantaneous-SNR measurement. The corresponding modeled system-level outage probability is
\begin{equation}
    P_{\mathrm{out},\gamma}(\gamma_{\mathrm{th}})
    =
    \Pr\left(\gamma_0\xi I_n^2 < \gamma_{\mathrm{th}}\right)=F_I\left(
    \sqrt{\frac{\gamma_{\mathrm{th}}}{\gamma_0\xi}}
    \right).
    \label{eq:system_outage}
\end{equation}

This formulation explicitly separates the measured irradiance statistics from a receiver-level performance model. The resulting $P_{\mathrm{out},\gamma}$ is therefore a model-based prediction obtained by mapping the measured irradiance CDF through Eqs.~(\ref{eq:snr_model})--(\ref{eq:system_outage}); neither instantaneous electrical SNR nor BER is measured directly in the present experiment. The formulation also does not imply any modification of the physical propagation channel.

\subsection{Temporal coherence time}

The temporal autocorrelation function of the normalized irradiance fluctuations is defined as
\begin{equation}
    R_I(\tau)=
    \frac{\left\langle \Delta I_n(t)\Delta I_n(t+\tau)\right\rangle}
    {\left\langle \Delta I_n^2(t)\right\rangle},
\end{equation}
where
\begin{equation}
    \Delta I_n(t)=I_n(t)-\langle I_n(t)\rangle.
\end{equation}

The coherence time $\tau_c$ is defined as the first delay for which the normalized autocorrelation drops below $1/e$:
\begin{equation}
    \tau_c=\min_{\tau>0}\left\{\tau: R_I(\tau)\leq \frac{1}{e}\right\}.
\end{equation}

\subsection{Level-crossing rate and average fade duration}

For a given irradiance threshold $I_{\mathrm{th}}$, a fade event is defined as a continuous time interval during which
\begin{equation}
    I_n(t)<I_{\mathrm{th}}.
\end{equation}

The downward level-crossing rate is estimated as
\begin{equation}
    \mathrm{LCR}_{\downarrow}(I_{\mathrm{th}})=
    \frac{N_{\downarrow}(I_{\mathrm{th}})}{T_{\mathrm{obs}}},
\end{equation}
where $N_{\downarrow}(I_{\mathrm{th}})$ is the number of downward crossings of the threshold, i.e., transitions from $I_n(t)\geq I_{\mathrm{th}}$ to $I_n(t)<I_{\mathrm{th}}$, and $T_{\mathrm{obs}}$ is the observation time. Only downward crossings are considered, since they mark the onset of fade events, consistently with the standard definition of fade duration in fading channels.

The average fade duration is computed as
\begin{equation}
    \mathrm{AFD}(I_{\mathrm{th}})=
    \frac{1}{N_f}\sum_{q=1}^{N_f} T_q,
\end{equation}
where $N_f$ is the number of fade events and $T_q$ is the duration of the $q$-th fade.

For a stationary fading process, the irradiance-domain outage probability, downward LCR, and AFD are related by~\cite{Goldsmith2005Wireless,Issaid2019LCRAODFSO}
\begin{equation}
\label{Pout_LCR_AFD}
    P_{\mathrm{out},I}(I_{\mathrm{th}})
    \simeq
    \mathrm{LCR}_{\downarrow}(I_{\mathrm{th}})
    \mathrm{AFD}(I_{\mathrm{th}}).
\end{equation}
This relation highlights that a given outage probability may result either from frequent short fades or from less frequent but longer fade events.

\section{Validation of the Emulated Turbulence Regimes}
\label{sec:results_chamber}

The statistical and temporal characterization results obtained from the emulation chamber demonstrate a consistent and physically meaningful evolution of the generated turbulence regimes as the hot-air temperature increases.

\begin{figure}[htbp]
    \centering
    \includegraphics[width=0.85\textwidth]{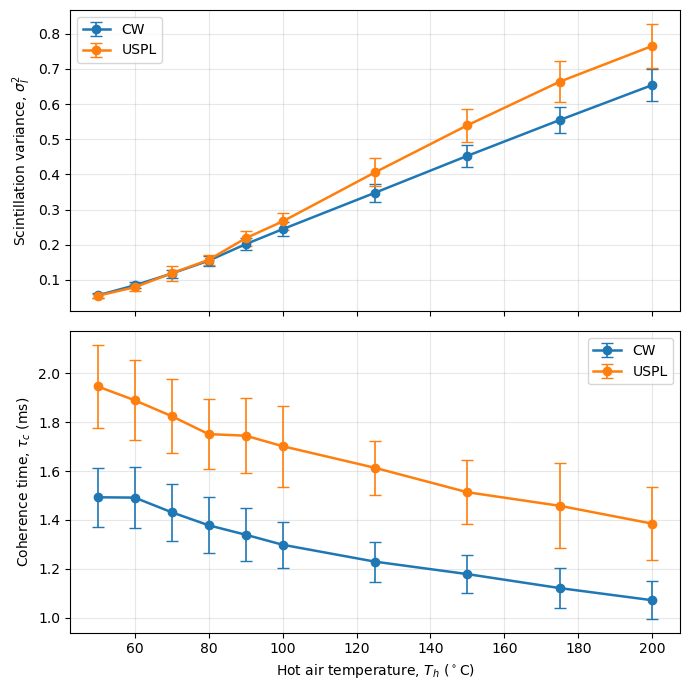}
    \caption{Evolution of the scintillation variance and coherence time as a function of the hot-air temperature. Markers represent the mean value over stationary time segments, and error bars indicate one standard deviation across segments. The monotonic increase in variance and the reduction in coherence time confirm that the chamber produces progressively stronger turbulence regimes.}
    \label{fig:variance_tau}
\end{figure}

Figure~\ref{fig:variance_tau} shows the evolution of scintillation variance and coherence time as the hot-air temperature is increased. The mean values over stationary time segments are represented by circular markers, whereas the superimposed error bars indicate the standard deviation across those segments, quantifying the intra-record variability rather than independent experimental repeatability. The variance increases monotonically for both CW and USPL transmission, confirming that stronger irradiance fluctuations are generated at higher temperature gradients. At the same time, the coherence time decreases, indicating faster temporal decorrelation as the turbulence strength increases.
The monotonic behavior shown in Fig.~\ref{fig:variance_tau} is consistent with the prior visible-laser calibration and with the wavelength scaling predicted by Eq.~\eqref{eq:wavelength_scaling}, further supporting the physical validity of the generated turbulence regimes.

At low turbulence levels, the scintillation variances of CW and USPL transmissions are nearly identical and exhibit small intra-record dispersion. This indicates that, in the weak-fluctuation regime, both sources experience essentially the same normalized irradiance variance. However, the coherence time remains larger for USPL even in this regime, suggesting that source-dependent effects appear primarily in the temporal dynamics of the detected signal before becoming evident in the variance. At higher temperatures, the systematic separation in scintillation variance suggests that source-dependent effects become more relevant as the turbulence-induced fluctuations increase.

\begin{figure*}[t]
    \centering
    \includegraphics[width=0.95\textwidth]{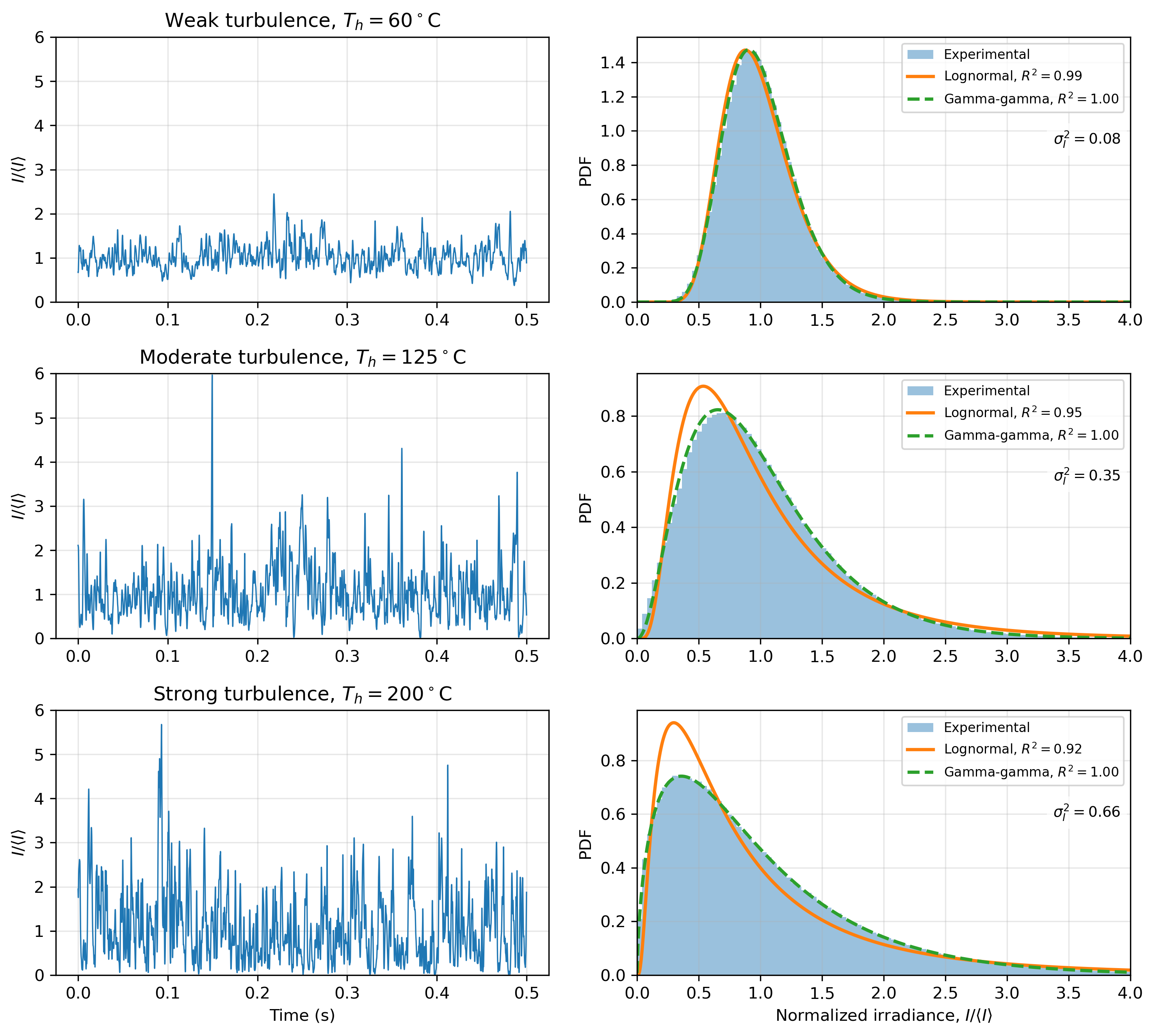}
    \caption{Representative normalized irradiance time series and empirical PDFs for weak, moderate, and strong turbulence regimes obtained using CW transmission. The distributions broaden and become increasingly asymmetric as the turbulence strength increases. The comparison with lognormal and gamma-gamma models confirms the expected transition toward stronger turbulence conditions and validates the statistical consistency of the emulated channel.}
    \label{fig:pdf_fitting}
\end{figure*}

Representative normalized irradiance time series and their corresponding empirical PDFs are shown in Fig.~\ref{fig:pdf_fitting} for three turbulence regimes. These results correspond to CW transmission and are used to validate the statistical characterization of the emulated turbulence channel. Since the propagation medium is independent of the optical waveform, the observed distributions mainly reflect the underlying channel statistics rather than a specific source-dependent effect.

The empirical PDFs exhibit the expected transition from weak to stronger turbulence regimes. For low temperature differences, the irradiance fluctuations are relatively mild and can be accurately approximated by both lognormal and gamma-gamma distributions. As the turbulence strength increases, the distributions become increasingly asymmetric and develop heavier tails. In these conditions, the gamma-gamma model provides a better fit than the lognormal distribution, which is consistent with the transition from weak to moderate or stronger turbulence regimes commonly considered in FSO channel modeling.

Although only representative CW results are shown in Fig.~\ref{fig:pdf_fitting}, the USPL measurements exhibited the same qualitative evolution with increasing turbulence strength. This supports the identification of the underlying turbulence regimes, while source- and receiver-dependent differences are examined separately in Section~7. The CW case is therefore used here as the reference for the statistical validation of the emulated channel.

Importantly, all the considered metrics evolve coherently across the full range of operating conditions, providing strong evidence of the stability and consistency of the proposed emulation chamber. This consistency validates the ability of the experimental setup to generate controlled turbulence regimes suitable for systematic FSO channel studies.

\section{Wave-Optics Calibration and Physical Consistency Assessment}
\label{sec:waveoptics_validation}

To provide a numerical counterpart to the experimentally generated turbulence regimes, a complementary wave-optics model was developed and calibrated against selected measured observables. The purpose of this model is not to replace the experimental characterization or to constitute an independent local measurement of the chamber turbulence, but to test whether a physically consistent complex-field propagation numerical model can reproduce the measured received-power behavior through an equivalent turbulent medium.

The input optical field was modeled as a collimated Gaussian beam and propagated through a sequence of statistically independent phase screens using a split-step Fresnel scheme, following standard wave-optics simulation approaches for optical propagation through turbulence~\cite{Andrews2005,Schmidt2010WaveOptics}. The complete chamber path was modeled as a short horizontal turbulent link. The propagation sequence can be written conceptually as
\begin{equation}
U_0(x,y)
\rightarrow
\mathcal{P}_{\Delta z/2}
\rightarrow
\exp[j\phi_1(x,y)]
\rightarrow
\mathcal{P}_{\Delta z/2}
\rightarrow
\cdots
\rightarrow
U_L(x,y),
\end{equation}
where $U_0(x,y)$ is the input Gaussian field, $\phi_m(x,y)$ denotes the turbulent phase screen associated with the $m$-th propagation step, $\mathcal{P}_{z}\{\cdot\}$ is the Fresnel propagation operator over a distance $z$, and $U_L(x,y)$ is the complex field at the receiver plane.

The simulated observable was chosen to match the experimental detection geometry. Since the detector remains fixed during the measurements and does not track the instantaneous beam centroid, the received signal corresponds to an untracked-receiver configuration. Accordingly, the simulated received power was computed as
\begin{equation}
P_{R}^{\mathrm{untracked}}
=
\iint_{A_{\mathrm{det}}}
|U_L(x,y)|^2\,dx\,dy,
\end{equation}
where $A_{\mathrm{det}}$ denotes the effective fixed collection area used in the wave-optics model.

The experimental receiver uses an InGaAs PIN photodetector with an
$80~\mu$m active-area diameter and an integrated free-space ball lens
with a $0.8$~mm clear aperture. These physical dimensions should not
be identified directly with the circular collection mask used in the
wave-optics model. The real receiver response also includes lens
transmission, focusing, angular acceptance, alignment, and coupling
onto the PIN active area, whereas the numerical observable represents
these effects through a simplified circular aperture. Accordingly,
$D_{\mathrm{det}}=1$~mm is retained as an effective collection and
aperture-averaging diameter at the receiver.


The normalized received power is then
\begin{equation}
P_{R,n}^{\mathrm{untracked}}
=
\frac{P_{R}^{\mathrm{untracked}}}
{\left\langle P_{R}^{\mathrm{untracked}}\right\rangle}.
\end{equation}
This quantity is the wave-optics counterpart of the experimentally measured normalized irradiance $I_n(t)$. Therefore, the simulated fluctuations include, in an aggregate way, local scintillation, speckle formation, beam wander, and finite detector-area averaging.

For reproducibility, the fixed parameters used in the reference wave-optics configuration are summarized in Table~\ref{tab:wo_parameters}. These quantities define the numerical equivalent model of the chamber and should be distinguished from experimentally measured local turbulence parameters. In particular, the turbulence-induced scintillation is introduced through 6 phase screens adding 3 subharmonics levels to accurately simulate low spatial frequencies due to large scale effects. These phase screens are generated from the modified von Kármán spectrum to consider both outer and inner scale effects. In this sense, both scales $L_0=5cm$ and $l_0=1mm$ have been selected in agreement to the physical configuration of the turbulence emulation chamber.

\begin{table}[t]
\centering
\caption{Reference parameters of the wave-optics model used for the chamber validation. The calibrated quantities $C_{n,\mathrm{eff}}^2$ and $v_{\mathrm{eff}}$ are reported separately in the corresponding calibration tables.}
\label{tab:wo_parameters}
\small
\setlength{\tabcolsep}{5pt}
\begin{tabular}{lc}
\hline
{Parameter} & {Reference value} \\
\hline
{Wavelength, $\lambda$} &
{$1550$~nm} \\
{Effective modeled path length, $L_{\mathrm{eff}}$} &
{$0.75$~m} \\
{Nominal input-beam diameter, $D_{\mathrm{beam}}$} &
{$20$~mm} \\
{Receiver configuration} &
{fixed, untracked circular aperture} \\
{Effective collection diameter, $D_{\mathrm{det}}$} &
{$1$~mm} \\
{Phase-screen spectrum / generator} &
{modified von K\'arm\'an / DFT--SH} \\
{Number of phase screens} &
{$6$} \\
{Subharmonic levels, $N_{\mathrm{sub}}$} &
{$3$} \\
{Outer scale, $L_0$} &
{$0.05$~m} \\
{Inner scale, $l_0$} &
{$1$~mm} \\
{Marginal-calibration grid} &
{$N=512$} \\
{Monte Carlo realizations (marginal calibration)} &
{$5\times10^4$} \\
\hline
\end{tabular}
\end{table}

Since the chamber does not provide a direct local measurement of the refractive-index structure parameter, an effective value $C_{n,\mathrm{eff}}^2$ was introduced. This parameter should not be interpreted as a local measurement of $C_n^2$ inside the chamber, but as the equivalent turbulence strength that allows the wave-optics model to reproduce the received-power statistics measured by the fixed detector. The initial estimate was obtained from the Rytov scaling for a horizontal path and was subsequently refined by matching both the normalized scintillation variance and the outage probability at $I_{\mathrm{th}}=0.5$, corresponding to a $-3$~dB threshold with respect to the mean received power.

For each turbulence regime, the effective value of $C_{n,\mathrm{eff}}^2$ was selected by minimizing the mismatch between the experimental and simulated first-order statistics,
\begin{equation}
C_{n,\mathrm{eff}}^2
=
\arg\min_{C_n^2}
\left[
\left(
\frac{\sigma_{P,\mathrm{WO}}^2(C_n^2)-\sigma_{I,\mathrm{exp}}^2}
{\sigma_{I,\mathrm{exp}}^2}
\right)^2
+
\left(
\frac{P_{\mathrm{out,WO}}(C_n^2)-P_{\mathrm{out,exp}}}
{P_{\mathrm{out,exp}}}
\right)^2
\right],
\end{equation}
where $\sigma_{P,\mathrm{WO}}^2$ is the predicted irradiance variance obtained with wave-optics simulation, $\sigma_{I,\mathrm{exp}}^2$ is the experimental irradiance variance measured, and $P_{\mathrm{out,WO}}$ and $P_{\mathrm{out,exp}}$ are the corresponding predicted and measured outage probabilities evaluated at $I_{\mathrm{th}}=0.5$. This calibration criterion gives equal relative weight to the global fluctuation strength and to the lower-tail probability around the representative outage threshold.

The calibrated values of $C_{n,\mathrm{eff}}^2$ for the weak, moderate, and strong turbulence regimes are summarized in Table~\ref{tab:wo_calibration}. The normalized variances and outage probabilities enter directly into the calibration objective, what verifies the calibration procedure consistency, checked below through the complete PDF/CDF shape, the Kolmogorov--Smirnov distance, spatial beam statistics, phase-screen structure-function verification, and sensitivity analyses.

\begin{table}[t]
\centering
\small
\caption{Wave-optics calibration of the emulated turbulence regimes. The simulated observable is the normalized power collected by a fixed detector, $P_{R,n}^{\mathrm{untracked}}$.}
\label{tab:wo_calibration}
\begin{tabular}{lccccc}
\hline
Regime & $C_{n,\mathrm{eff}}^2$ & $\sigma_{I,\mathrm{exp}}^2$ & $\sigma_{P,\mathrm{WO}}^2$ & $P_{\mathrm{out,exp}}$ & $P_{\mathrm{out,WO}}$ \\
\hline
Weak, $T_h=60^\circ\mathrm{C}$     & $1.0\times10^{-8}$  & 0.085 & 0.089 & 0.020 & 0.0188 \\
Moderate, $T_h=125^\circ\mathrm{C}$ & $4.5\times10^{-8}$  & 0.349 & 0.347 & 0.194 & 0.1934 \\
Strong, $T_h=200^\circ\mathrm{C}$   & $1.20\times10^{-7}$ & 0.656 & 0.632 & 0.313 & 0.3218 \\
\hline
\end{tabular}
\end{table}

\begin{figure}[t]
\centering
\includegraphics[width=\linewidth]{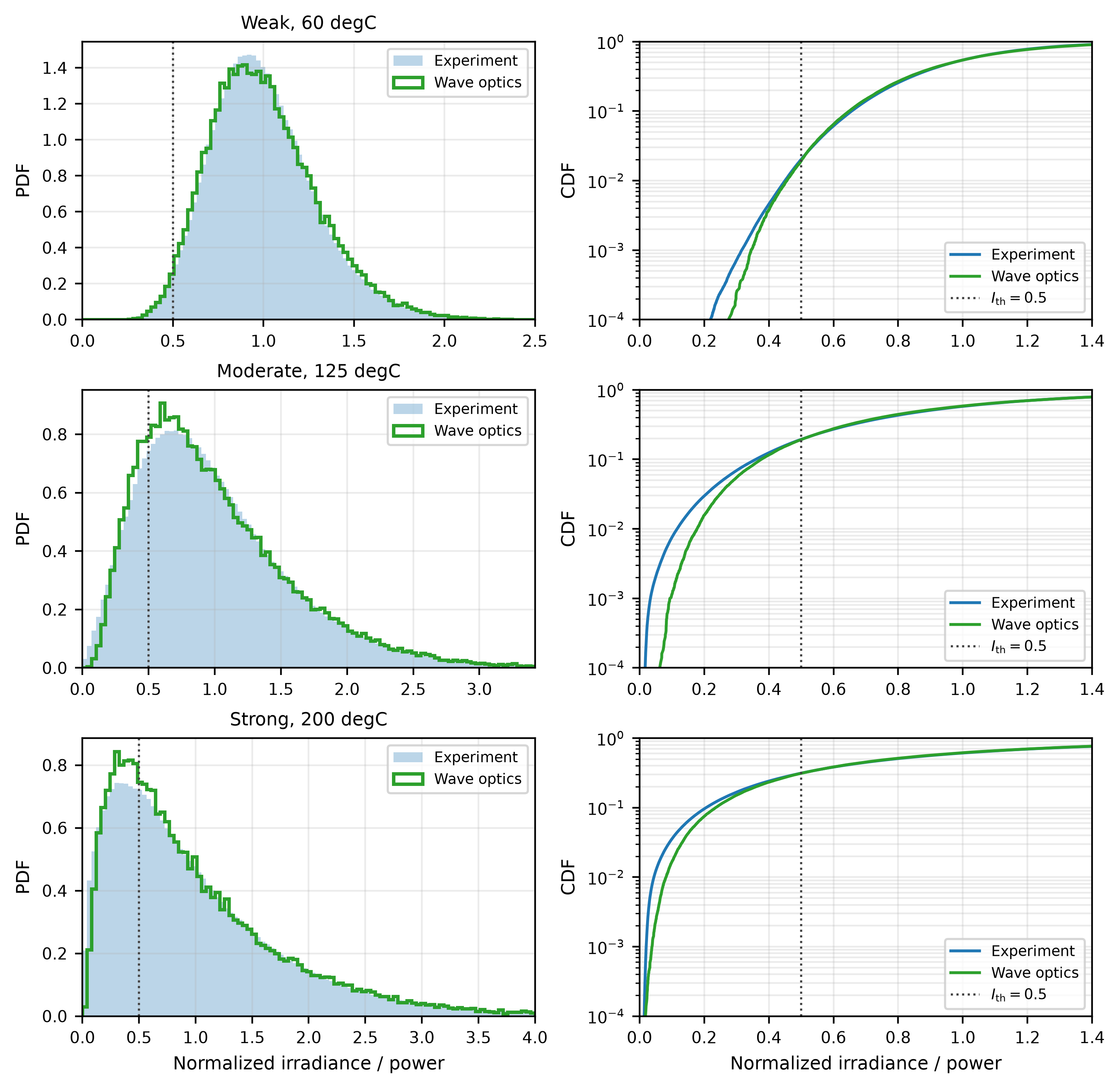}
\caption{Experimental and wave-optics comparison for the calibrated weak, moderate, and strong turbulence regimes. The left column compares the empirical normalized irradiance distribution with the wave-optics received-power distribution obtained from Monte Carlo phase-screen simulations. The right column shows the corresponding lower-tail empirical CDFs in semilogarithmic scale, emphasizing the agreement around the representative outage threshold \(I_{\rm th}=0.5\), indicated by the vertical dotted line.}
\label{fig:wo_pdf_cdf}
\end{figure}

Figure~\ref{fig:wo_pdf_cdf} compares the experimental distributions with the corresponding wave-optics results for the three calibrated regimes. The experimental PDFs are also compared with lognormal and gamma-gamma fits, while the wave-optics distribution is represented directly from the Monte Carlo samples without imposing an analytical fading model. The comparison confirms that the wave-optics model reproduces the broadening and increasing asymmetry of the received-power distribution as the turbulence strength increases. In addition, the lower-tail CDFs show good agreement around the $-3$~dB outage threshold.

A quantitative comparison of the complete empirical distributions was also performed using the Kolmogorov--Smirnov distance between the experimental and wave-optics CDFs. The obtained values remained below 0.03 for the three regimes, indicating that the model reproduces not only the variance and the outage probability, but also the overall shape of the received-power distribution. Small residual discrepancies were observed in the extreme lower tail of the moderate and strong regimes. In particular, the wave-optics model slightly underestimates the depth of the rarest low-power events. These differences mainly affect very low percentiles and do not significantly compromise the agreement at the $-3$~dB outage threshold used in the communication-oriented analysis.

The wave-optics model also provides access to spatial quantities that are not directly available from the scalar received-power measurements. In particular, the simulated beam centroid dispersion increases with the calibrated turbulence strength, confirming that the power collected by the fixed detector contains a relevant contribution from beam wander in addition to local scintillation and speckle. This result is qualitatively consistent with the footprint evolution observed experimentally along the folded optical path and supports the interpretation of the chamber as a multi-effect turbulence emulator.

A temporal extension of the wave-optics model was then introduced using a frozen-flow hypothesis. In this approach, the calibrated phase screens are translated transversely with an effective velocity, producing correlated time series of the received power at the fixed detector. For the \(m\)-th phase screen, the dynamic phase can be written as
\begin{equation}
\phi_m(x,y,t)=\phi_m(x-v_{\mathrm{eff}}t,y),
\end{equation}
where, in the present implementation, a common transverse velocity is assumed for all phase screens. The time-dependent received power is then computed from the same untracked detector observable,
\begin{equation}
P_{R}^{\mathrm{untracked}}(t)
=
\iint_{A_{\mathrm{det}}}
|U_L(x,y,t)|^2\,dx\,dy,
\end{equation}
and normalized by its temporal mean.

This temporal extension allows the first-order and second-order properties of the emulated channel to be calibrated separately. The effective turbulence strength $C_{n,\mathrm{eff}}^2$ controls the marginal received-power distribution, including variance, CDF shape, and outage probability, whereas the effective frozen-flow velocity $v_{\mathrm{eff}}$ controls the temporal decorrelation scale. For each regime, $v_{\mathrm{eff}}$ was selected by minimizing the relative mismatch between the simulated and experimental coherence time, downward LCR, and AFD, through the metric $J(v_{\mathrm{eff}})$ expressed as
\begin{equation}
J(v_{\mathrm{eff}})
=
\frac{1}{3}
\left[
\left(
\frac{\tau_c-\tau_{c,\mathrm{exp}}}{\tau_{c,\mathrm{exp}}}
\right)^2
+
\left(
\frac{\mathrm{LCR}_{\downarrow}-\mathrm{LCR}_{\downarrow,\mathrm{exp}}}
{\mathrm{LCR}_{\downarrow,\mathrm{exp}}}
\right)^2
+
\left(
\frac{\mathrm{AFD}-\mathrm{AFD}_{\mathrm{exp}}}
{\mathrm{AFD}_{\mathrm{exp}}}
\right)^2
\right].
\end{equation}

The temporal calibration was applied to the weak, moderate, and strong turbulence regimes while keeping the previously calibrated $C_{n,\mathrm{eff}}^2$ values fixed. The resulting nominal velocities and simulated temporal metrics are summarized in Table~\ref{tab:wo_temporal_calibration}. Since $\tau_c$, downward LCR, and AFD enter directly into the objective used to select $v_{\mathrm{eff}}$, their agreement is likewise interpreted as temporal calibration consistency. The increase of the calibrated $v_{\mathrm{eff}}$ with turbulence strength is physically compatible with the faster decorrelation observed experimentally, while the marginal quantities remain controlled by $C_{n,\mathrm{eff}}^2$, showing that the temporal calibration does not alter the first-order statistics.

\begin{table}[t]
\centering
\small
\caption{Frozen-flow temporal calibration of the wave-optics model. Experimental and simulated temporal metrics are compared at the nominal effective velocities selected by the calibration objective for each turbulence regime. The threshold is $I_{\mathrm{th}}=0.5$.}
\label{tab:wo_temporal_calibration}
\setlength{\tabcolsep}{2pt}
\begin{tabular}{lccccc}
\hline
Regime & $v_{\mathrm{eff}}$ & $\tau_c$ exp./WO & LCR exp./WO & AFD exp./WO & $J$ \\
& m/s & ms & $\mathrm{s}^{-1}$ & ms & \\
\hline
Weak, $T_h=60^\circ\mathrm{C}$      & 0.55 & 1.48 / 1.30 & 25.2 / 22.8  & 0.80 / 0.87 & $1.6\times10^{-2}$ \\
Moderate, $T_h=125^\circ\mathrm{C}$ & 0.70 & 1.24 / 1.00 & 156.9 / 155.34 & 1.24 / 1.22 & $1.26\times10^{-2}$ \\
Strong, $T_h=200^\circ\mathrm{C}$   & 0.85 & 1.08 / 0.88 & 238.8 / 233.8 & 1.31 / 1.35 & $1.25\times10^{-2}$ \\
\hline
\end{tabular}
\end{table}

As an additional consistency check, the simulated values also satisfy the approximate relation $P_{\mathrm{out},I}\simeq \mathrm{LCR}_{\downarrow}\mathrm{AFD}$ within the expected finite-sample deviations. This confirms that the frozen-flow time series reproduce not only the individual temporal metrics, but also their joint interpretation as a temporal decomposition of the outage probability.

\begin{figure}[t]
    \centering
    \includegraphics[width=0.95\linewidth]{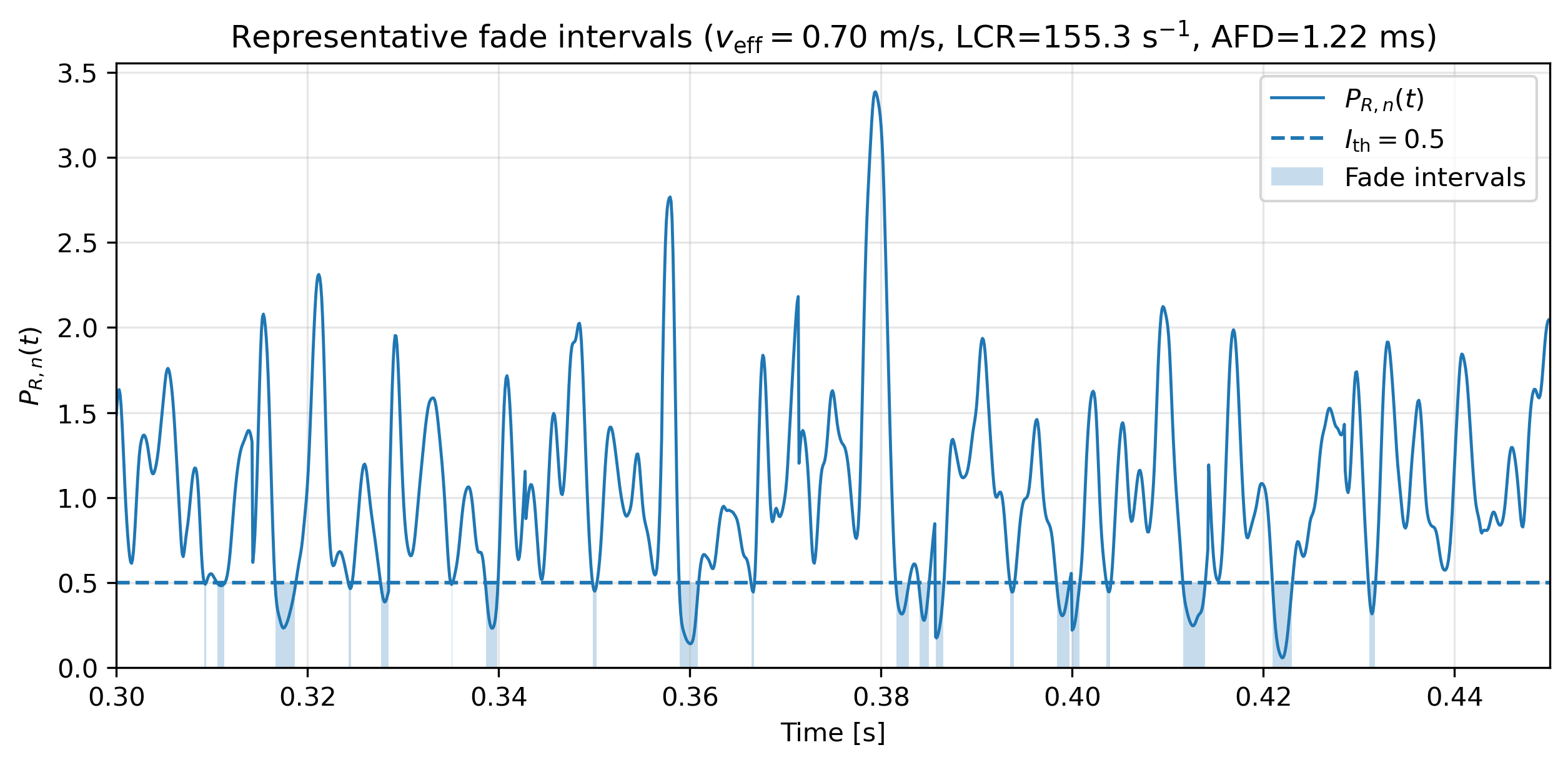}
    \caption{Simulated frozen-flow time series for the calibrated moderate turbulence regime, using an effective transverse velocity \(v_{\mathrm{eff}}=0.70~\mathrm{m/s}\). The horizontal threshold identifies the representative outage level, while the highlighted intervals mark simulated fade events used to estimate the downward level-crossing rate and average fade duration.}
    \label{fig:frozen_flow_fades}
\end{figure}

Figure~\ref{fig:frozen_flow_fades} illustrates a representative simulated frozen-flow time series for the calibrated moderate turbulence regime. The horizontal threshold identifies the outage level, while the highlighted intervals correspond to simulated fade events. This representation makes explicit the connection between outage probability, downward level-crossing rate, and average fade duration. The same procedure was applied to the weak and strong regimes, confirming that the wave-optics model can reproduce not only the marginal received-power statistics, but also the second-order temporal behavior of the emulated turbulence channel.

It should be emphasized that $v_{\mathrm{eff}}$ is an effective model parameter and should not be interpreted as a direct local measurement of the airflow velocity inside the chamber. Instead, it represents the equivalent transverse motion of the turbulent phase structures that reproduces the temporal fluctuations observed by the fixed detector.

In implementing frozen flow, the different spectral representations of the main-grid DFT and subharmonic components were explicitly taken into account. The DFT contribution was translated using the periodic Fourier-shift operator, whereas the subharmonic modes were translated directly according to their actual spatial frequencies. This prevents the low-frequency subharmonic content from being artificially constrained to the periodic DFT grid. Comparisons with whole-screen Fourier translation showed negligible changes in the resulting temporal metrics for the calibrated regimes.

Additional sensitivity analyses, not shown here for brevity, confirmed that the calibrated wave-optics response is robust with respect to reasonable variations around the reference model values of effective collection diameter, nominal input-beam diameter, number of subharmonic levels, and turbulence inner and outer scales. In particular, a dedicated receiver-aperture sensitivity study confirmed that replacing the effective $1$~mm collection diameter by the physical $0.8$~mm lens clear aperture, followed by recalibration of $C_{n,\mathrm{eff}}^2$, did not provide a simultaneous improvement of the marginal and distribution-level agreement. These sweeps support the numerical reference configuration summarized in Table~\ref{tab:wo_parameters}, but do not convert the effective model dimensions into independent experimental metrology.
Direct verification of the phase-screen structure function also confirmed that the DFT-SH phase-screen generator reproduces the target von Kármán statistics with sufficient numerical accuracy over the spatial range relevant to the chamber geometry, consistently with established phase-screen accuracy analyses~\cite{Charnotskii2020PhaseScreens,Chen2020PhaseScreens}.

The calibration procedure described here constrains the effective marginal and temporal parameters, whereas the agreement of the complete distributions, the low Kolmogorov--Smirnov distances, the spatial behavior, and the numerical phase-screen checks provide additional evidence that the measured received-power statistics are compatible with complex-field propagation through the equivalent turbulent medium. This provides a reproducible numerical counterpart to the experimental chamber characterization before the CW/USPL comparison discussed in the following section.

\section{Representative Use Case: CW and Ultrashort-Pulse Laser Comparison}
\label{sec:cw_uspl}
The comparison between continuous-wave (CW) and ultrashort-pulse laser (USPL) transmission reveals systematic differences in both the statistical and temporal characteristics of the received signal.

From a purely statistical perspective, the CW/USPL difference in scintillation strength depends on the turbulence regime. Under weak turbulence, the USPL scintillation variance is slightly lower than that of CW, whereas under moderate and strong turbulence the USPL signal exhibits a clearly larger scintillation variance. The empirical probability density functions and cumulative distribution functions further show that USPL presents a larger probability mass in the low-irradiance region for the representative conditions considered, increasing the likelihood of deep fades.

\begin{figure}[htbp]
    \centering
    \includegraphics[width=0.85\textwidth]{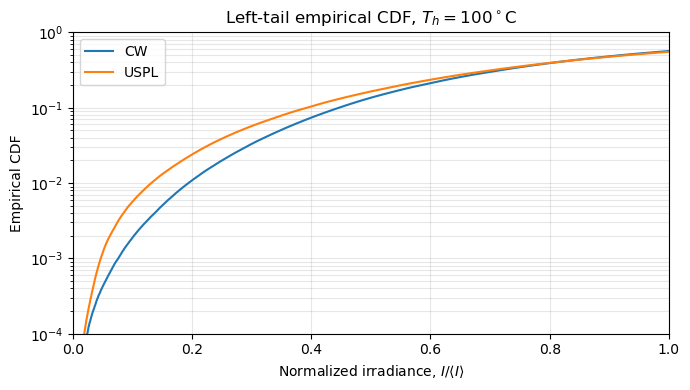}
    \includegraphics[width=0.85\textwidth]{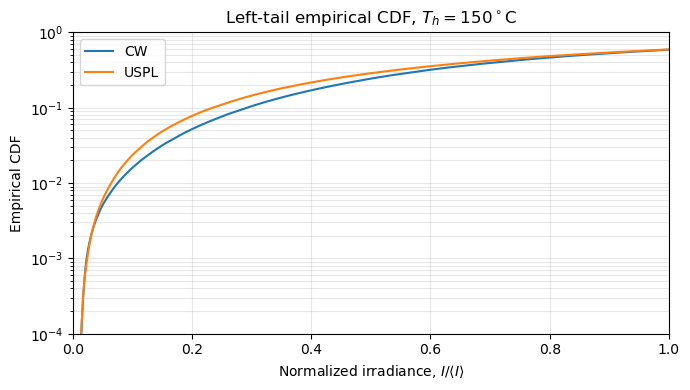}
    \includegraphics[width=0.85\textwidth]{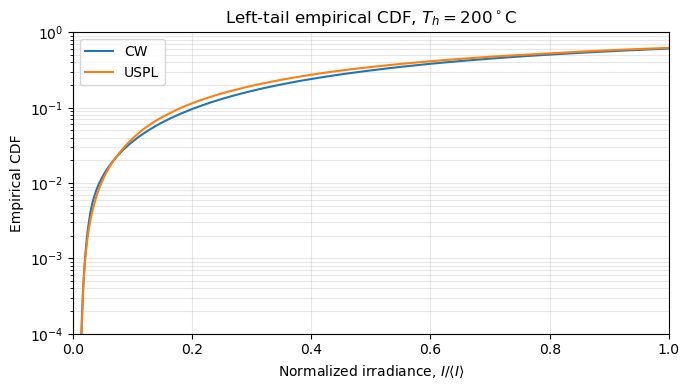}
    \caption{Left-tail empirical cumulative distribution functions of the normalized irradiance for CW and USPL transmission at representative temperature conditions ($T_h=100$, 150, and 200$^\circ$C). USPL transmission shows a higher probability mass in the low-irradiance region for the cases shown, indicating a greater likelihood of deep fades.}
    \label{fig:left_tail_cdf}
\end{figure}
The left-tail empirical CDFs in Fig.~\ref{fig:left_tail_cdf} confirm that USPL transmission presents a larger probability mass in the low-irradiance region. This explains the higher irradiance-domain outage probability observed for USPL. At moderate and strong turbulence, this behavior is also consistent with the larger USPL scintillation variance, whereas the weak regime shows a small reversal in the variance itself.

\begin{figure}[htbp]
    \centering
    \includegraphics[width=0.8\textwidth]{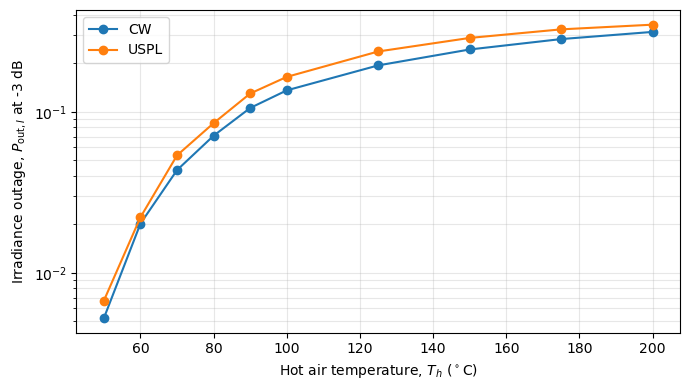}
    \includegraphics[width=0.85\textwidth]{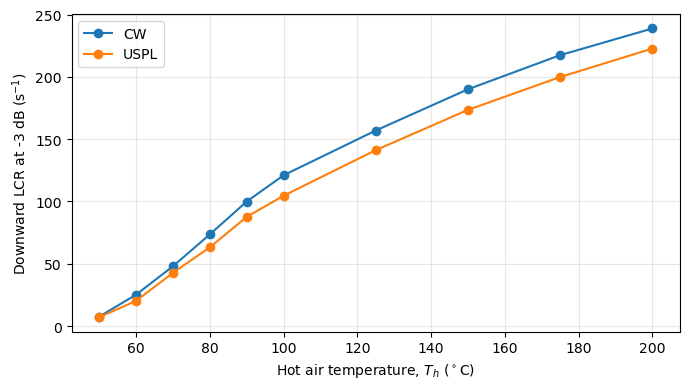}
    \includegraphics[width=0.85\textwidth]{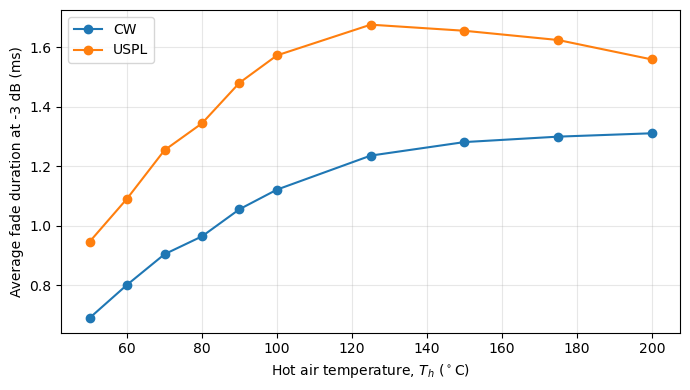}
    \caption{Irradiance-domain outage probability, downward level-crossing rate, and average fade duration at a threshold of $-3$~dB with respect to the mean irradiance. USPL exhibits lower LCR and longer fade durations in the three representative regimes. The irradiance-domain outage is similar in the weak regime and larger for USPL under moderate and strong turbulence.}
    \label{fig:outage_lcr_afd}
\end{figure}
Figure~\ref{fig:outage_lcr_afd} provides a temporal interpretation of the fading process. At the representative $-3$~dB threshold, USPL shows a lower downward LCR and a higher AFD in all three regimes, indicating that fading events occur less frequently but last longer. The irradiance-domain outage difference is small in the weak regime and becomes clearly positive for USPL under moderate and strong turbulence.

The temporal analysis provides additional insight into this behavior. For a given turbulence condition, USPL transmission exhibits a larger coherence time, a lower downward LCR, and a higher AFD than CW transmission. These temporal differences are systematic across the representative regimes even though the scintillation-variance difference itself is regime dependent. In other words, USPL fades occur less frequently than in the CW case, but they tend to last longer once they occur.

The numerical values for three representative operating regimes are summarized in Table~\ref{tab:representative_metrics}. Values were extracted from the same preprocessed normalized irradiance traces used in the statistical analysis, with $I_{\mathrm{th}}=0.5$ for the outage, LCR, and AFD estimates.
The consistency between the first-order outage probability and the second-order fading metrics was also verified through Eq.~(\ref{Pout_LCR_AFD}). For all representative regimes in Table~\ref{tab:representative_metrics}, the product $\mathrm{LCR}_{\downarrow}\mathrm{AFD}$ closely matches the directly estimated irradiance-domain outage probability. This confirms that the reported LCR and AFD values provide a coherent temporal decomposition of the same fading events responsible for the measured outage probability. At the representative threshold, the USPL records combine a lower crossing rate with longer fade durations. In the moderate and strong regimes this produces a clearly larger outage probability, whereas in the weak regime the mean outage values remain very close.

\begin{table}[htbp]
    \centering
    \small
    \setlength{\tabcolsep}{4pt}
    \caption{Representative CW/USPL irradiance and fading metrics for selected turbulence regimes. Each entry is reported as CW/USPL.}
    \label{tab:representative_metrics}
    \begin{tabular}{cccccc}
        \hline
        Regime ($T_h$) & $\sigma_I^2$ & $\tau_c$ & $P_{\mathrm{out},I}$ & $\mathrm{LCR}_{\downarrow}$ & AFD \\
        ($^\circ$C) & & (ms) & at $-3$~dB & (s$^{-1}$) & (ms) \\
        \hline
        Weak (60)      & 0.085/0.079 & 1.48/1.88 & 0.020/0.022 & 25.2/20.3   & 0.80/1.09 \\
        Moderate (125) & 0.349/0.408 & 1.24/1.64 & 0.194/0.237 & 156.9/141.2 & 1.24/1.68 \\
        Strong (200)   & 0.656/0.774 & 1.08/1.40 & 0.313/0.347 & 238.8/222.7 & 1.31/1.56 \\
        \hline
    \end{tabular}
\end{table}

The segment-level bootstrap analysis provides an additional robustness check on the CW/USPL differences. Table~\ref{tab:bootstrap_contrasts} reports the observed differences together with 95\% confidence intervals obtained from the moving-block bootstrap. The scintillation-variance difference changes sign between the weak and moderate regimes, whereas the coherence-time difference remains positive in all three cases.

\begin{table}[htbp]
    \centering
    \small
    \setlength{\tabcolsep}{5pt}
    \caption{CW/USPL differences and 95\% moving-block-bootstrap confidence intervals for the representative turbulence regimes. Differences are defined as USPL minus CW. The intervals quantify intra-record robustness rather than repeatability across independent acquisitions.}
    \label{tab:bootstrap_contrasts}
    \begin{tabular}{ccccc}
        \hline
        Regime ($T_h$) &
        $\Delta\sigma_I^2$ &
        95\% CI &
        $\Delta\tau_c$ (ms) &
        95\% CI (ms) \\
        \hline
        Weak (60)      & $-0.0054$ & $[-0.0088,-0.0017]$ & $+0.399$ & $[0.365,0.440]$ \\
        Moderate (125) & $+0.0581$ & $[0.0459,0.0671]$  & $+0.384$ & $[0.358,0.410]$ \\
        Strong (200)   & $+0.1113$ & $[0.0967,0.1252]$  & $+0.314$ & $[0.286,0.345]$ \\
        \hline
    \end{tabular}
\end{table}

These intervals show that the sign reversal of the weak-regime scintillation difference is not produced by the segment-to-segment dispersion within the corresponding records. More importantly for the CW/USPL comparison, the positive variance differences at moderate and strong turbulence and the positive coherence-time differences in all three regimes remain clearly separated from zero under the block-bootstrap sensitivity analysis.

The fading metrics show a similarly clear result at the representative $-3$~dB threshold. Table~\ref{tab:fading_bootstrap_contrasts} reports CW/USPL differences obtained from the 10~s block analysis. The LCR difference is negative and the AFD difference positive in all three regimes, with the corresponding 95\% confidence intervals remaining separated from zero. In contrast, the weak-regime outage difference is not resolved from zero, whereas moderate and strong turbulence show a clear positive USPL outage increment.

\begin{table}[htbp]
    \centering
    \small
    \setlength{\tabcolsep}{3.5pt}
    \caption{CW/USPL fading-metric differences at $I_{\mathrm{th}}=0.5$ ($-3$~dB) with 95\% bootstrap confidence intervals obtained from non-overlapping 10~s blocks. Differences are defined as USPL minus CW.}
    \label{tab:fading_bootstrap_contrasts}
    \begin{tabular}{ccccccc}
        \hline
        Regime &
        $\Delta P_{\mathrm{out},I}$ & 95\% CI &
        $\Delta\mathrm{LCR}_{\downarrow}$ & 95\% CI &
        $\Delta\mathrm{AFD}$ & 95\% CI \\
        & & & (s$^{-1}$) & (s$^{-1}$) & (ms) & (ms) \\
        \hline
        Weak &
        $+0.0017$ & $[-0.0017,0.0056]$ &
        $-5.30$ & $[-7.78,-2.49]$ &
        $+0.285$ & $[0.235,0.339]$ \\
        Moderate &
        $+0.0424$ & $[0.0356,0.0498]$ &
        $-15.52$ & $[-18.74,-11.56]$ &
        $+0.436$ & $[0.403,0.468]$ \\
        Strong &
        $+0.0340$ & $[0.0302,0.0376]$ &
        $-15.98$ & $[-18.74,-13.27]$ &
        $+0.247$ & $[0.229,0.266]$ \\
        \hline
    \end{tabular}
\end{table}

A threshold-sensitivity analysis was additionally performed for the strong turbulence regime, where the large number of fade events provides sufficient statistics over a broad range of thresholds. The longer fade duration observed for USPL was maintained throughout the range considered. The downward level-crossing rate showed a stronger dependence on the selected threshold, while retaining the lower USPL value around the representative $-3$~dB operating point used in the communication-oriented analysis.

From a communication-oriented perspective, the irradiance-domain outage is essentially comparable in the weak regime and increases for USPL under moderate and strong turbulence at the representative $-3$~dB threshold. Therefore, the measurements do not indicate an inherent USPL advantage at the physical-channel level.

A different picture is obtained only after introducing the receiver-level model. Since both sources operate under equal average optical power, the USPL waveform has a much larger optical PAOPR, but the fraction of this optical peak-power advantage that is converted into an electrical-SNR benefit depends on the detector and receiver response. We therefore represent this effect through the effective parameter $\xi$ rather than assuming the ideal optical PAOPR is fully available at the receiver.

When the measured irradiance statistics are mapped through the SNR model, the predicted system-level outage decreases for USPL relative to CW for sufficiently large $\xi$. This is a model-based receiver-level prediction, not a direct BER or SNR measurement, and should not be interpreted as an improvement of the turbulence channel itself.

Using Eqs.~(\ref{eq:snr_model})--(\ref{eq:system_outage}), increasing $\xi$ shifts the equivalent irradiance threshold toward lower values. Thus, less favorable irradiance-domain statistics can coexist with a lower \emph{modeled} receiver-level outage.

\begin{figure}[tbhp]
    \centering
    \includegraphics[width=0.85\textwidth]{fig/comparativa_outageI_m3dB_CW_USPL.png}
    \includegraphics[width=0.85\textwidth]{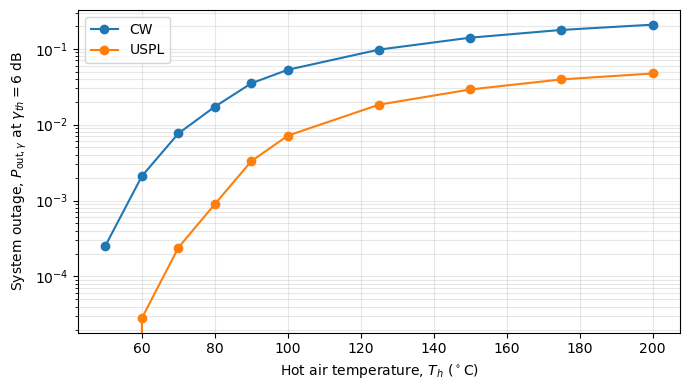}
    \caption{Comparison between measured irradiance-domain outage and model-based receiver-level SNR outage. At the representative $-3$~dB irradiance threshold, USPL shows comparable outage in the weak regime and higher outage under moderate and strong turbulence. When the measured irradiance statistics are mapped through the effective gain factor $\xi$, the model predicts a lower receiver-level outage for USPL, illustrating the distinction between physical channel statistics and modeled detection-level performance.}
    \label{fig:physical_vs_system_outage}
\end{figure}
The distinction between channel-level measurements and receiver-level modeling is illustrated in Fig.~\ref{fig:physical_vs_system_outage}. In the irradiance domain, the USPL case is not systematically advantageous: its outage is comparable to CW in the weak regime and larger under moderate and strong turbulence at the representative threshold. After applying the effective SNR mapping, the model predicts a reduced receiver-level outage for USPL. This predicted benefit arises from the assumed receiver response to the pulsed waveform rather than from an improvement of the turbulence channel itself.

For the illustrative result in Fig.~\ref{fig:physical_vs_system_outage}, $\xi=10$ is used as a conservative effective-gain scenario, far below the ideal optical duty-cycle PAOPR. This value is not experimentally calibrated in the present work. Its purpose is to illustrate the sensitivity of the modeled outage to a plausible receiver-level gain; the actual $\xi$ would have to be determined from the detector impulse response, receiver bandwidth, noise regime, and post-detection processing.

\begin{figure}[htbp]
    \centering
    \includegraphics[width=0.85\textwidth]{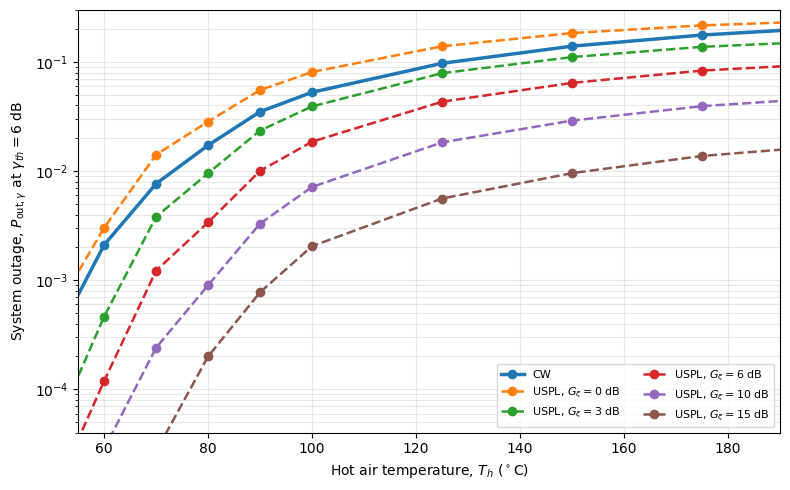}
    \caption{Sensitivity of the model-based receiver-level outage probability to the effective gain parameter $G_\xi=10\log_{10}\xi$. The CW reference uses $\xi=1$ (\mbox{$G_\xi=0$~dB}), while USPL curves are shown for increasing assumed values of $G_\xi$. The figure illustrates the dependence of the predicted outage on the receiver-level gain parameter and does not represent a direct SNR or BER measurement.}
    \label{fig:system_outage_xi_sweep}
\end{figure}

To make this model dependence explicit, Fig.~\ref{fig:system_outage_xi_sweep} presents the predicted receiver-level outage for different values of $G_\xi=10\log_{10}\xi$. The sweep should be interpreted as a sensitivity analysis: increasing $G_\xi$ lowers the modeled outage, while the magnitude of the predicted USPL advantage remains contingent on the effective gain actually delivered by the receiver chain.

This sensitivity analysis illustrates that any predicted system-level gain is associated with the assumed receiver response to the temporal structure of the optical waveform, not with a modification of the turbulence channel. Accordingly, $\xi$ (or $G_\xi$) should be interpreted as an effective system-model parameter whose experimental calibration requires characterization of the complete receiver chain.

The analysis therefore demonstrates a possible mechanism by which a transmission scheme with less favorable irradiance-domain statistics could nevertheless exhibit lower modeled receiver-level outage. Establishing the magnitude of that benefit experimentally requires direct receiver characterization and, ultimately, BER/SNR measurements.

\section{Discussion}
\label{sec:discussion}
The primary contribution of this work is the development and validation of a controlled turbulence emulation platform; the CW/USPL comparison serves as a representative use case illustrating its capability to distinguish between channel-level and system-level performance effects in turbulent free-space optical links.

Hot-air optical turbulence generators have been previously developed and characterized, mainly for adaptive-optics testing and beam-wander studies~\cite{Keskin:06,Kaushal2011BeamWander}. 
More recent FSO-oriented chambers have also demonstrated controlled strong-fluctuation regimes and detailed physical characterization based on temperature, airflow, humidity, inertial-subrange analysis, $C_n^2$, Fried parameter, and beam-profile measurements~\cite{Rajbhandari2015Controlled,Dhruv2026Chamber}.

The contribution of the platform implemented in this paper lies in its integrated architecture and in the optical-channel characterization enabled by this configuration: forced hot/cold-air mixing and active extraction are combined with a folded multi-segment path to increase the effective interaction length within a compact geometry, and the resulting channel is characterized through communication-oriented marginal and temporal fading observables. These include irradiance PDF/CDF, coherence time, outage probability, LCR, and AFD, and the platform is demonstrated through a CW/USPL transmission use case at 1550~nm.
An additional differentiating aspect of the proposed platform is that the experimentally generated regimes are not only characterized empirically, but also mapped onto an equivalent wave-optics model. This provides a physical digital counterpart of the chamber, linking the measured received-power statistics to complex-field propagation, beam wander, speckle formation, and finite-aperture detection.

This positioning is complementary to recent chamber studies focused on the local fluid-dynamic origin of the turbulence. In the present work, $C_{n,\mathrm{eff}}^2$ and $v_{\mathrm{eff}}$ are deliberately treated as equivalent optical-channel parameters rather than direct local measurements, while the emphasis is placed on reproducing the received-power distribution and the communication-relevant fading dynamics.

The experimental observations do not support a uniform reduction of turbulence-induced irradiance fluctuations with ultrashort-pulse transmission. Instead, the scintillation-variance difference is regime dependent: it is slightly negative in the weak regime and becomes clearly positive under moderate and strong turbulence. At the same time, the temporal behavior is more systematic, with USPL producing longer coherence times, lower downward LCR, and longer fade durations. The bootstrap intervals obtained from the stationary segments confirm that these trends are robust with respect to intra-record variability for the representative regimes considered, while not constituting a test of repeatability across independent experimental runs. A separate 10~s block analysis at $I_{\mathrm{th}}=0.5$ confirms the lower USPL downward LCR and longer USPL AFD in all three regimes; the corresponding outage increment is clearly resolved only for moderate and strong turbulence. A threshold sweep also shows that the LCR ordering becomes threshold dependent for deeper fades, so the ``less frequent but longer'' interpretation is tied to the representative communication threshold rather than assumed to hold universally.


This behavior introduces a trade-off between temporal stability and fade persistence. On one hand, the increased coherence time may facilitate synchronization, channel estimation, and adaptive receiver operation due to reduced fast fluctuations. On the other hand, the longer fade durations may degrade performance in the absence of appropriate mitigation techniques such as interleaving or forward error correction.

From a system-design perspective, the lower downward LCR observed for USPL transmission may be beneficial for channel tracking, adaptive thresholding, and receiver gain control, since the detected irradiance evolves more slowly. However, the larger AFD implies that, once a fade occurs, it may affect a longer sequence of transmitted symbols. Therefore, the potential system-level advantage of USPL transmission should be assessed not only in terms of average BER, but also in terms of burst-error statistics and the effectiveness of interleaving or forward-error correction.

The channel measurements and the receiver-level model together show that irradiance-domain behavior and modeled system performance need not follow the same trend. Within the simplified SNR mapping, the effective gain $\xi$, associated with the temporal concentration of USPL power, can reduce the predicted receiver-level outage. However, the magnitude of this reduction is conditional not only to the PAOPR of the USPL source, but also to the detector impulse response, receiver bandwidth, noise regime, and post-detection processing.

These findings suggest that the evaluation of optical transmission schemes in turbulent environments should explicitly distinguish between physical channel characterization and system-level performance metrics. Failure to make this distinction may lead to misleading conclusions regarding the benefits of different optical sources. The present results are also consistent with previous indoor FSO chamber studies employing mode-locked laser carriers in degraded propagation media. In particular, Lin et al.~\cite{Lin2020SmokeModeLocked} showed that the effective communication performance depends not only on the propagation impairment itself, but also on the optical source characteristics and receiver response. Our results extend this interpretation to turbulence-induced fading conditions, showing that CW and USPL transmission may exhibit different modeled system-level outage behavior even under nominally equivalent chamber turbulence conditions.


Accordingly, the experimentally established result concerns the irradiance and fading statistics at the detector output, whereas the potential USPL advantage at the system level remains a model-based prediction. Any such advantage should not be attributed to mitigation of the turbulence channel; its experimental validation requires characterization of the receiver chain and direct communication-performance measurements.

\section{Conclusion}
\label{sec:conclusion}
This work presented the experimental characterization of a controlled atmospheric turbulence emulation chamber, implemented to improve the practical analysis of free-space optical link in a configurable laboratory testbed. The chamber was shown to generate consistent turbulence regimes by means of controlled hot- and cold-air streams mixing along an extended optical path. This increase in the turbulence chamber effective length has been achieved both through the angle of the air injection and through the forced circulation of air toward the vents by means of exhaust fans. The measured scintillation variance, coherence time, outage probability, level-crossing rate, and average fade duration evolved coherently with the hot-air temperature, supporting the validity of the chamber as a controlled and statistically stable testbed for systematic FSO channel characterization.

A complementary wave-optics model of the chamber was also developed to provide a physical consistency check of the emulated turbulence regimes. By modeling the chamber as a short horizontal turbulent link with phase screens and a fixed untracked detector, the model reproduced the measured scintillation variance, outage probability, and received-power distributions for the weak, moderate, and strong regimes using effective values of \(C_{n,\mathrm{eff}}^2\). A frozen-flow temporal extension further allowed the measured coherence time, downward LCR, and AFD to be reproduced through regime-dependent effective velocities. This supports the interpretation that the experimentally observed fluctuations are compatible with complex-field propagation through an equivalent turbulent medium, including both marginal fading statistics and second-order temporal dynamics.

As a representative use case of the platform, continuous-wave and ultrashort-pulse laser transmission at 1550~nm were compared under nominally equivalent chamber turbulence conditions and equal average optical power. The scintillation-variance difference was found to be regime dependent: USPL was slightly below CW in the weak regime but clearly above it under moderate and strong turbulence. In contrast, at the representative $-3$~dB threshold, USPL consistently exhibited a longer coherence time, lower level-crossing rate, and longer fade duration. The irradiance-domain outage remained comparable to CW in the weak regime and was higher for USPL under moderate and strong turbulence. Bootstrap confidence intervals based on stationary 1~s segments and non-overlapping 10~s fading-analysis blocks confirmed that these representative CW/USPL differences are robust with respect to intra-record variability. A threshold-sensitivity analysis further showed that the LCR ordering is not universal at deep thresholds, while the longer USPL fade duration persists over the tested range.

When the measured irradiance distributions are subsequently mapped through an effective receiver-level SNR model, the USPL case is predicted to exhibit a reduced outage probability for sufficiently large $\xi$. This constitutes a model-based sensitivity result rather than a direct SNR or BER measurement. It therefore identifies a plausible receiver-level mechanism associated with the temporal concentration of optical power, while the experimentally validated conclusion remains that the physical turbulence channel itself is not improved by the source waveform. These findings emphasize the importance of distinguishing measured channel statistics from modeled system-level performance when assessing pulsed optical transmission through turbulent FSO channels.


\backmatter

\bmsection{Funding}
This work has been supported by the Spanish Ministerio de Ciencia, Innovación y Universidades, under Grant PID2025-169935NB-I00. 

\bmsection{Acknowledgments}
The authors acknowledge Peta Optik for its collaboration within the ENLACE project.

\bmsection{Disclosures}
The authors declare no conflicts of interest.

\bmsection{Data availability}
Data underlying the results presented in this paper may be obtained from the authors upon reasonable request.

\bibliography{referencias}

\end{document}